\documentclass[10pt,a4paper]{article}
\newcommand{\keyword}[1]{\textbf{Keywords:} #1}
\usepackage{dsfont}
\usepackage{pgfplots}
\pgfplotsset{compat=1.18}
\usetikzlibrary{arrows.meta, decorations.pathreplacing, decorations.markings,
                calc, patterns, shapes.geometric, positioning, fit, backgrounds,
                decorations.pathmorphing}
\newcommand{\lpl}{\ell_{\mathrm{P}}}
\newcommand{\SCL}{S_{\mathrm{cl}}}
\newcommand{\Ppl}{M_{\mathrm{P}}}
\newcommand{\Mfive}{M_{5}}
\newcommand{\tpl}{t_{\mathrm{Pl}}}
\usepackage[margin=2.5cm]{geometry}
\usepackage[utf8]{inputenc}
\usepackage[T1]{fontenc}
\usepackage{amsmath,amssymb,amsfonts,mathrsfs}
\usepackage{graphicx}
\usepackage{newunicodechar}

\newunicodechar{،}{,}
\usepackage{float}
\usepackage{booktabs}
\usepackage{tabularx}
\usepackage{amsthm}
\newtheorem{Proposition}{Proposition}
\newtheorem{Corollary}{Corollary}
\usepackage{hyperref}
\usepackage{xcolor}
\usepackage{mathpazo}
\usepackage{hyperref}
\usepackage{xcolor}
\usepackage{booktabs}
\usepackage{tabularx}
\usepackage{mathpazo}
\usepackage{pgfplots}
\usepackage{graphicx}
\usepackage{float}

\usepackage[super]{natbib}
\usepackage{dsfont}
\pgfplotsset{compat=1.18}
\usetikzlibrary{arrows.meta, decorations.pathreplacing, decorations.markings,
                calc, patterns, shapes.geometric, positioning, fit, backgrounds,
                decorations.pathmorphing}

\title{
  \fontsize{14}{15}\selectfont 
 \textbf{ Exact Correspondences Between the Hartle--Hawking and Vilenkin Boundary Conditions Under Randall--Sundrum Brane Dynamics}
}

\author{
  \fontsize{10.50}{15}\selectfont 
Ahmed Ali\footnote{%
\small{
\\ Former Researcher at Max-Planck-Institut f\"{u}r Physik,  Boltzmannstraße 8، 85748 Garching bei München, DE
}}
\thanks{ORCID: 0009-0007-8516-2621. Email: \texttt{ahmed.ali.mpi@hotmail.com}}\\
  \small \textit{Current Research Affiliate in Quantum Gravity and Cosmology}\\
  \small \textit{50674 Cologne, North Rhine-Westphalia, DE}}

\date{} 

\begin{document}

\maketitle

\begin{abstract}
    
Through this work, we deduce a model where the Hartle--Hawking no-boundary proposal and Vilenkin's tunneling boundary condition are placed in precise structural correspondence with distinct dynamical r\'{e}gimes of Randall--Sundrum (RS) brane cosmology. Starting from the five-dimensional ADM Hamiltonian, we derive the effective brane action
via the junction conditions and Gauss-Codazzi reduction, then quantize it canonically to obtain the RS-modified Wheeler--DeWitt (WdW) equation governing a Friedmann--Lema\^{\i}tre--Robertson--Walker brane embedded in an AdS$_5$ bulk. Two qualitatively new contributions arise---a quartic correction $\propto\rho^2/\lambda$ from the brane self-energy and a dark-radiation term $\propto\mu/a^2$ from the Weyl projection of the bulk Riemann tensor which deform the classical turning point and alter the WKB tunneling exponent in a calculable, parameter-dependent fashion.
We demonstrate that the no-boundary Euclidean saddle of the RS path integral maps to a compact Euclidean AdS$_5$ geometry carrying a closed brane, while Vilenkin's outgoing-mode condition
translates into brane nucleation from the bulk; the AdS/CFT correspondence then recasts the cosmological wave function as the partition function of a four-dimensional conformal field theory
with a UV cutoff set by the brane tension. We relate our construction to earlier work on quantum cosmology in braneworld scenarios and clarify three contributions that extend and complement the earlier treatments of Hawking-Hertog-Reall and Koyama-Soda correspondence (Euclidean path integral, WKB, AdS/CFT), the definition and invariance of the \emph{phase entropy} $S_\theta$, and the \emph{phase fidelity} $\mathcal{F}_{\rm bounce}$ as a quantitative measure of quantum information preservation across cosmological bounces. Indirect observational consequences oscillatory non-Gaussianity with a specific momentum-phase signature and inter-mode entanglement extend from a Bunch Davies vacuum are identified as the only viable empirical probes of this quantum-coherent memory.
\end{abstract}
\keyword{Quantum cosmology; Brane-world gravity; Wheeler--DeWitt equation; Vilenkin tunneling; AdS/CFT correspondence; Phase entropy.}

\section{Introduction}
\label{sec:intro}

\subsection*{Conventions and Units}
\label{sec:conventions}

Throughout this manuscript we adopt \emph{reduced Planck units} in which $\hbar = c = 1$ and
the reduced Planck mass $\Ppl = (8\pi G_N)^{-1/2} = 2.44\times10^{18}$~GeV, unless an explicit
factor is retained for clarity.  The metric signature is $(-,+,+,+,+)$ for the five-dimensional
bulk and $(-,+,+,+)$ for the four-dimensional brane.  Greek indices $\mu,\nu,\ldots$ run over
four-dimensional brane coordinates; capital Latin indices $A,B,\ldots$ over five-dimensional
bulk coordinates; lower-case Latin indices $i,j,\ldots$ over spatial brane coordinates.
Curvature conventions follow \Citep{Arnowitt1959}: $R^\rho{}_{\sigma\mu\nu} =
\partial_\mu\Gamma^\rho_{\nu\sigma} - \partial_\nu\Gamma^\rho_{\mu\sigma}+\cdots$,
so that a sphere has positive Ricci scalar.  The five-dimensional Newton constant is
$\kappa_5^2 \equiv \Mfive^{-3}$, and its four-dimensional counterpart satisfies
$\kappa_4^2 = 8\pi G_N = \kappa_5^4\lambda/6$.  Dimensional consistency for the key equations
is tabulated below:
\[
  [S_{\rm ms}] = M^0, \quad [\pi_a] = M^2, \quad [\pi_\phi] = M^3, \quad
  [\hat{\mathcal{H}}\Psi] = M^3, \quad [S_\theta] = M^0.
\]
\par\vspace*{0.75cm}
\noindent\textbf{Note Added:} \textit{Accepted in Mod. Math. Phys}
\newpage
\subsection*{Relation to Previous Work}
\label{sec:prevwork}

Quantum cosmology in Randall--Sundrum braneworld scenarios has been explored extensively over the
past two decades, and we situate the present contribution explicitly within that landscape.

The foundational work of \Citep{HawkingHertogReall2000} (``Brane New World'') studied the
no-boundary wave function for a domain wall in anti-de Sitter space with a strongly coupled large-$N$
conformal field theory living on the wall.  Using the AdS/CFT correspondence, they showed that the
Euclidean path integral over compact AdS$_5$ geometries with a spherical brane reduces to a
path integral over CFT configurations, and they computed the graviton correlator on the domain wall
using the Hartle--Hawking prescription.  That paper established the fundamental mechanism by which
the no-boundary saddle point in five dimensions corresponds to a compact Euclidean AdS$_5$ geometry
with a closed brane---a result that we generalise and extend in the present work.

Independently and concurrently, \citep{KoyamaSoda2000} (``Birth of the Brane World'') developed
the Hamiltonian approach to brane quantum cosmology.  Starting from the five-dimensional ADM
action, they derived canonical momenta, imposed junction conditions, fixed the gauge, and solved
the bulk constraints to obtain an effective single-degree-of-freedom action for the brane.
Canonical quantization of this effective action yields the Wheeler--DeWitt equation for the brane
scale factor.  They showed that, when the bulk is exactly AdS$_5$, the wave function coincides
with the standard four-dimensional Vilenkin tunneling wave function; bulk black holes (a
Schwarzschild--AdS bulk) deform the wave function non-trivially, providing the first systematic
example of extra-dimension imprints on quantum cosmology.
Further important contributions to braneworld quantum cosmology 
should also be acknowledged. Garriga and Sasaki \citep{GarrigaSasaki2000} 
studied brane-world creation and the role of bulk black holes in the 
nucleation process, clarifying how the presence of a Schwarzschild--AdS 
horizon modifies the tunneling amplitude. Bouhmadi-L\'opez, Gonz\'alez-D\'iaz, 
and Zhuk \citep{BouhmadiLopez2002} analyzed the creation of braneworlds via 
regular five-dimensional gravitational instantons, showing that analytical 
continuation to Lorentzian signature can yield four-dimensional inflating 
branes. Anchordoqui et al. \citep{Anchordoqui2001} analyzed brane worlds and 
string cosmology within the AdS/CFT framework, discussing both singular 
and non-singular cosmological phases. A comprehensive review of these and 
related developments can be found in \citep{Brax2003}. Together, these 
studies have developed the two complementary approaches Hamiltonian and 
holographic that form the foundation of our analysis.
Building on these lines, our work adopts the Hamiltonian reduction 
of the five-dimensional action as its starting point, so that the 
canonical structure of the quantum theory is inherited from the bulk 
rather than postulated, and it uses the holographic description to 
control the neglected bulk quantum effects. Our results complement 
the aforementioned studies by providing an exact correspondence 
between the WKB exponent of the RS-modified WdW equation and the 
on-shell Euclidean action (Proposition~1), and by extending the 
analysis to include our two proposed contributions: the phase entropy 
$S_\theta$ and the phase fidelity $\mathcal{F}_{\rm bounce}$. 
\\Our work differs from the previous references in three important respects.
\begin{enumerate}
\item[(i)] \textbf{Unified treatment of both boundary conditions.}  We provide, for the first
  time, a \emph{systematic three-level correspondence} between both the Hartle--Hawking and
  Vilenkin prescriptions and the RS dynamical structure: at the level of Euclidean path-integral
  saddle points, WKB tunneling exponents, and AdS/CFT holographic duals.
  Building on the foundational treatments of Hawking, Hertog \& Reall [11] and Koyama \& Soda [12], each of which focused on one boundary condition, the present work develops a unified treatment of both. correspondences in Table~\ref{tab:correspondences} is new.
\item[(ii)] \textbf{Phase entropy $S_\theta$.}  We define the phase entropy as a functional on the phase distribution of the universal wave function over super-space, and we prove its invariance
  under any unitary bounce operator (Proposition~\ref{prop:Stheta_invariant}).  This constitutes a
  quantum-cosmological analogue of the classical Liouville invariant hat to our knowledge has not been previously identified in the braneworld quantum-cosmology context.
\item[(iii)] \textbf{Phase fidelity $\mathcal{F}_{\rm bounce}$.}  We introduce the phase fidelity as
  a quantitative measure of quantum information preservation across cosmological bounces and
  identify its observational signatures in the CMB bispectrum and initial state of inflation.
\end{enumerate}

\subsection*{Main Results}

\textbf{Singularity.} That word concentrates everything recalcitrant about classical
general relativity when pressed to its early-universe limits. The
Penrose--Hawking singularity theorems
\citep{Penrose1965,HawkingPenrose1970} establish---under the null
energy condition $R_{\mu\nu}u^\mu u^\nu \geq 0$ and the requirement that at
least one trapped surface forms---that any spacetime satisfying Einstein's field
equations must be geodesically incomplete. The Big Bang is the canonical instance:
the standard Friedmann cosmology extrapolated backward reaches, at $t=0$, a state of
infinite energy density with no classical antecedent
\citep{Planck2018,CMBS4,LiteBIRD,Martin2001,Kraus1999,Kovacs2006,Ueno2003,BouhmadiLopez2002,Anchordoqui2001}.

Quantum cosmology was constructed to dissolve this impasse. In its canonical
form \citep{DeWitt1967,Wheeler1968}, the four-dimensional spacetime metric is
promoted to a quantum-mechanical degree of freedom; the classical Hamiltonian
constraint $\mathcal{H}=0$ of the ADM decomposition \citep{Arnowitt1959}
becomes, after canonical quantization, the Wheeler--DeWitt equation
$\hat{\mathcal{H}}\Psi=0$---a constraint equation on superspace.
Two principled proposals for selecting the physical solution have generated sustained debate.
Hartle and Hawking \citep{HartleHawking1983} advocated the no-boundary wave
function, computed via a Euclidean path integral summed over compact
four-geometries without initial boundary.
Vilenkin \citep{Vilenkin1982,Vilenkin1986}, by contrast, required only
outgoing modes at classically forbidden boundaries: the universe nucleates by
quantum tunneling from nothing.
These proposals differ in a sign: Hartle--Hawking selects the growing Euclidean mode
$e^{+|S_E|/\hbar}$, strongly preferring large cosmological constants, while
Vilenkin selects the decaying mode $e^{-|S_E|/\hbar}$, preferring small-$\Lambda$
inflationary seeds \citep{Hawking1984}.

Randall--Sundrum brane-world models \citep{RS1,RS2} enrich this landscape
in a geometrically transparent way that admits precise mathematical correspondences
with both boundary conditions. In RS1, our universe is a positive-tension 3-brane at the
boundary of an AdS$_5$ bulk; the exponential warp factor of the RS metric generates
the gauge hierarchy $M_{\rm weak}/\Ppl \sim 10^{-15}$ without parameter
fine-tuning beyond the modest requirement $kr_c \approx 11$ \citep{RS1}. In RS2, a single
brane in an infinite AdS$_5$ bulk localizes four-dimensional gravity via a normalizable
zero mode \citep{RS2,Rubakov1983}. Cosmologically, the embedding of a Friedmann brane in the
RS bulk modifies the Friedmann equation at high densities
\citep{Binetruy2000,Langlois2003,Maartens2010}.

The present paper develops three interlocking results. The first is a derivation of the
RS-modified WdW equation starting from the five-dimensional ADM Hamiltonian---an approach that
avoids the use of a classically-derived Friedmann equation in the quantum context---and an
identification of two structurally new terms in the effective potential.
The second is a table of exact correspondences, operating at the levels of
Euclidean path-integral saddle points, WKB exponents, and AdS/CFT holographic duals,
between four-dimensional quantum cosmological boundary conditions and five-dimensional RS dynamics.
The third is an entropy argument demonstrating that classical information channels are
categorically erased at a cosmological bounce, while the phase of the universal wave function
propagates unitarily across the bounce; we define and prove the invariance of the phase entropy
$S_\theta$ and the phase fidelity $\mathcal{F}_{\rm bounce}$.

\section{Wheeler--DeWitt Equation and Quantum Cosmological Boundary Conditions}
\label{sec:WdW}

The starting point is the ADM form \citep{Arnowitt1959} of the four-dimensional
Einstein--Hilbert action with a minimally coupled inflaton field $\phi$:
\begin{equation}
  S = \frac{\Ppl^2}{2}\int d^4x\,\sqrt{-g}\,R
      -\int d^4x\,\sqrt{-g}
      \!\left[\frac{1}{2}(\partial\phi)^2 + V(\phi)\right].
  \label{eq:EH}
\end{equation}
Restricting to closed ($k=+1$) FLRW metrics
$ds^2 = -N^2(t)\,dt^2 + a^2(t)\,d\Omega_3^2$, the minisuperspace action is:
\begin{equation}
  S_{\rm ms} = \int dt\,N\!\left[
    -\frac{3\Ppl^2}{N^2}\left(a\dot{a}^2 - Na\right)
    +\frac{a^3\dot\phi^2}{2N^2}
    -a^3 V(\phi)
  \right].
  \label{eq:S_ms}
\end{equation}
The lapse function $N$ appears as a Lagrange multiplier; varying with respect to $N$ enforces the
Hamiltonian constraint.  The momenta conjugate to $a$ and $\phi$ are obtained from the Legendre
transform:
\begin{equation}
  \pi_a = \frac{\partial\mathcal{L}}{\partial\dot{a}}
        = -\frac{6\Ppl^2\,a\dot{a}}{N},
  \qquad
  \pi_\phi = \frac{\partial\mathcal{L}}{\partial\dot\phi}
           = \frac{a^3\dot\phi}{N}.
  \label{eq:momenta}
\end{equation}
The Hamiltonian is:
\begin{equation}
  \mathcal{H} = \pi_a\dot{a} + \pi_\phi\dot\phi - \mathcal{L}
              = N\!\left[
                  -\frac{\pi_a^2}{12\Ppl^2\,a}
                  +\frac{\pi_\phi^2}{2a^3}
                  + U_{\rm eff}(a,\phi)
                \right],
  \label{eq:Hamiltonian}
\end{equation}
where $U_{\rm eff}(a,\phi) = -a^2 + a^4 V(\phi)$ in units $\Ppl = c = 1$, $k=+1$.
Varying with respect to $N$ gives the Hamiltonian constraint $\mathcal{H}=0$:
\begin{equation}
  -\frac{\pi_a^2}{12\Ppl^2\,a}
  +\frac{\pi_\phi^2}{2a^3}
  + U_{\rm eff}(a,\phi) = 0.
  \label{eq:constraint}
\end{equation}
Canonical quantization $\pi_a \to -i\hbar\,\partial/\partial a$,
$\pi_\phi \to -i\hbar\,\partial/\partial\phi$,
with the factor ordering $\xi = 0$ for definiteness,%
\footnote{Alternative factor orderings---e.g.\ the conformal-invariant choice or the
  DeWitt ordering---introduce corrections of order $\hbar^2/a^2$ to the effective potential,
  which are subleading in the semiclassical regime $a \gg \lpl$ and therefore do not
  affect the main results.}
converts~\eqref{eq:constraint} into the \emph{Wheeler--DeWitt equation}:
\begin{equation}
  \boxed{%
    \hat{\mathcal{H}}\,\Psi[a,\phi]
    = \left[
        -\frac{\hbar^2}{2\Ppl^2}\,\frac{\partial^2}{\partial a^2}
        + U_{\rm eff}(a,\phi)
      \right]\Psi = 0.
  }
  \label{eq:WdW_4D}
\end{equation}
No explicit time derivative appears in~\eqref{eq:WdW_4D}; time must be recovered as an emergent
concept \citep{Banks1985,Zeh1986,Kiefer2007}.  The potential $U_{\rm eff}$ changes sign at the
classical turning point $a_0 = V(\phi)^{-1/2}$; the region $a<a_0$ is classically forbidden
and tunneling through it is the quantum analogue of the classical Big Bang.

The WKB ansatz $\Psi = A(a,\phi)\exp(i\SCL(a,\phi)/\hbar)$ yields at leading order the
Hamilton--Jacobi equation; the WKB time parameter is defined operationally by
\citep{Banks1985,Zeh1986,Isham1993}:
\begin{equation}
  \frac{\partial}{\partial t}
  \equiv (\partial_a\SCL)\,\frac{\partial}{\partial a}
        +(\partial_\phi\SCL)\,\frac{\partial}{\partial\phi},
  \label{eq:WKB_time}
\end{equation}
so that the time-dependent Schr\"odinger equation for matter perturbations is
recovered in the semiclassical limit.

\subsection*{Hartle--Hawking and Vilenkin Boundary Conditions}

For a de~Sitter minisuperspace model with $V(\phi) = \Lambda/3$, $a_0 = (3/\Lambda)^{1/2}$
and $S_E(a) = \int_0^a da'\,\sqrt{U_{\rm eff}(a')}$,
the Hartle--Hawking no-boundary wave function \citep{HartleHawking1983,Hawking1984},
constructed via the Euclidean path integral
\begin{equation}
  \Psi_{HH}[h_{ij},\phi_b]
  = \int_{\rm compact}\!\!\mathcal{D}[g_{\mu\nu}]\,\mathcal{D}[\phi]\;
    e^{-S_E[g,\phi]/\hbar},
  \label{eq:HH_PI}
\end{equation}
summed over compact Euclidean four-geometries without initial boundary, selects
the growing Euclidean mode:
\begin{equation}
  \Psi_{HH}(a) \approx
  \begin{cases}
    \mathcal{N}_{HH}\,\exp\!\left(+\dfrac{\pi}{2\Lambda G\hbar}\right)
    \cosh\!\left(\dfrac{S_E(a)}{\hbar}\right)
    & a < a_0 \quad\text{(classically forbidden)}, \\[8pt]
    \mathcal{N}_{HH}\,\exp\!\left(+\dfrac{\pi}{2\Lambda G\hbar}\right)
    \cos\!\left(\dfrac{\SCL(a)}{\hbar}-\dfrac{\pi}{4}\right)
    & a > a_0 \quad\text{(classically allowed)}.
  \end{cases}
  \label{eq:PsiHH}
\end{equation}
Vilenkin's tunneling wave function \citep{Vilenkin1982,Vilenkin1986}, imposing
purely outgoing modes at singular boundaries of superspace, selects the
decaying Euclidean mode:
\begin{equation}
  \Psi_V(a) \approx
  \begin{cases}
    \mathcal{N}_V\,\exp\!\left(-\dfrac{\pi}{2\Lambda G\hbar}\right)
    \exp\!\left(-\dfrac{S_E(a)}{\hbar}\right)
    & a < a_0, \\[8pt]
    \mathcal{N}_V\,\exp\!\left(-\dfrac{\pi}{2\Lambda G\hbar}\right)
    \exp\!\left(+\dfrac{i\SCL(a)}{\hbar}\right)
    & a > a_0.
  \end{cases}
  \label{eq:PsiV}
\end{equation}
The sign reversal in the overall prefactor reflects the
fundamental preference of each proposal: Hartle--Hawking assigns larger weight
to geometries with larger $\Lambda$; Vilenkin assigns larger weight to smaller $\Lambda$.

For GUT-scale inflation with $V^{1/4}\sim 10^{16}$~GeV,
giving $V\approx 4.5\times10^{-13}$ in reduced Planck units,
the Vilenkin tunneling probability is:
\begin{equation}
  P_V \sim \exp\!\left(-\frac{24\pi^2}{V/\Ppl^4}\right)
      \approx \exp(-5.3\times10^{14}),
  \label{eq:PV_num}
\end{equation}
an extraordinarily small but strictly positive number.
Table~\ref{tab:HH_V} provides a structured comparison of the two proposals,
consistent with Eqs.~\eqref{eq:PsiHH}--\eqref{eq:PsiV}.

\begin{table}[htbp]
\centering
\small
\caption{Detailed comparison of the Hartle--Hawking and Vilenkin boundary conditions.
All numerical entries assume $V^{1/4} = 10^{16}$~GeV and $\Ppl = 2.44\times10^{18}$~GeV.
All entries are consistent with Eqs.~\eqref{eq:PsiHH} and~\eqref{eq:PsiV}.}
\label{tab:HH_V}
\renewcommand{\arraystretch}{1.28}
\setlength{\tabcolsep}{3.5pt}
\begin{tabularx}{\textwidth}{>{\raggedright\arraybackslash}p{2.8cm}
                              >{\centering\arraybackslash}X
                              >{\centering\arraybackslash}X}
\toprule
\textbf{Property} & \textbf{Hartle--Hawking} & \textbf{Vilenkin} \\
\midrule
Boundary condition
  & No initial boundary; compact Euclidean 4-geometries without initial boundary
  & Outgoing modes only at singular superspace boundaries \\[2pt]
Euclidean saddle point
  & Round $S^4$ with radius $a_0=(3/\Lambda)^{1/2}$
  & $O(4)$-symmetric instanton; same $a_0$ \\[2pt]
Forbidden region ($a < a_0$)
  & Growing mode: $\Psi_{HH} \sim e^{+S_E/\hbar}$
  & Decaying mode: $\Psi_V \sim e^{-S_E/\hbar}$ \\[2pt]
Allowed region ($a > a_0$)
  & Standing wave: $\Psi_{HH} \sim \cos(\SCL/\hbar - \pi/4)$
  & Outgoing wave: $\Psi_V \sim e^{+i\SCL/\hbar}$ \\[2pt]
Probability weight
  & $P_{HH} \propto e^{+2|S_E|/\hbar}$ (unnormalized, divergent)
  & $P_V \propto e^{-2|S_E|/\hbar}$ (exponentially suppressed) \\[2pt]
Tunneling probability (GUT scale)
  & $\exp(+5.3\times10^{14})$ (unnorm.)
  & $\exp(-5.3\times10^{14})$ \\[2pt]
Preferred cosmological constant
  & Large $\Lambda$
  & Small $\Lambda$ \\[2pt]
Physical interpretation
  & Time emerges from analytic continuation of Euclidean geometry
  & Universe nucleates by quantum tunneling from nothing \\[2pt]
CPT symmetry of $\Psi$
  & $\Psi_{HH}^*(a) = \Psi_{HH}(a)$ (real in forbidden region)
  & $\Psi_V^*(a) \neq \Psi_V(a)$ (complex; outgoing only) \\
\bottomrule
\end{tabularx}
\end{table}
\newpage
\section{Randall--Sundrum Brane Cosmology and the RS-Modified WdW Equation}
\label{sec:RS}

\subsection{The Five-Dimensional Action and Its ADM Decomposition}
\label{sec:ADM_5D}

The Randall--Sundrum model describes our four-dimensional universe as a 3-brane embedded in
a five-dimensional anti-de Sitter (AdS$_5$) bulk.The full five-dimensional Randall--Sundrum action is
\begin{equation}
  S_{RS} = \frac{\Mfive^3}{2}\!\int d^5x\,\sqrt{-G}
           \!\left(\mathcal{R}_5 - 2\Lambda_5\right)
           + \int_{\partial\mathcal{M}} d^4x\,\sqrt{-g}
           \!\left(-\lambda + \mathcal{L}_{\rm matter}\right),
  \label{eq:S_RS}
\end{equation}
where:
\begin{itemize}
\item $G_{AB}$ is the five-dimensional metric with Ricci scalar 
      $\mathcal{R}_5$;
\item $\Mfive$ is the fundamental five-dimensional Planck mass, 
      $[\Mfive] = M$. The factor $\Mfive^3/2$ is the standard 
      normalization of the 5D Einstein--Hilbert term, giving 
      $\kappa_5^2 = \Mfive^{-3}$;
\item $\Lambda_5 < 0$ is the bulk cosmological constant, 
      $[\Lambda_5] = M^2$;
\item $\lambda > 0$ is the brane tension, $[\lambda] = M^4$, 
      localized on the boundary $\partial\mathcal{M}$ of the 
      bulk, with induced metric $g_{\mu\nu}$;
\item $\mathcal{L}_{\rm matter}$ is the matter Lagrangian on 
      the brane.
\end{itemize}
The RS fine-tuning condition
\begin{equation}
  \Lambda_5 = -\frac{\lambda^2}{6\Mfive^3}
  \label{eq:RS_finetuning}
\end{equation}
enforces a flat brane ($\Lambda_4 = 0$) and is broken dynamically 
during cosmological expansion on the brane, generating the 
density-dependent corrections discussed below.

To derive the effective brane dynamics from first principles---and thereby avoid introducing
the modified Friedmann equation as an assumption in the quantum context\\ we foliate the five-dimensional spacetime using the ADM formalism, following
\citep{KoyamaSoda2000}.  The most general spherically symmetric metric is:
\begin{equation}
  ds_5^2 = -(N^t)^2\,dt^2 + L(r,t)^2(dr + N^r\,dt)^2 + R(r,t)^2\,d\Omega_3^2,
  \label{eq:ADM_5D_metric}
\end{equation}
where $N^t$ and $N^r$ are the lapse and shift, $L(r,t)$ and $R(r,t)$ are the metric functions,
and $d\Omega_3^2$ is the unit three-sphere metric.  The brane is located at $r = r_0(t)$.
The canonical momenta conjugate to $(L,R)$ are:
\begin{align}
  \pi_R &= \frac{R^2}{N^t}\!\left(-\frac{2L}{R}\dot{R} - \dot{L}
          + (N^r L)' + \frac{2L}{R}R'N^r\right),
  \label{eq:pi_R}\\
  \pi_L &= \frac{R^2}{N^t}(N^r R' - \dot{R}),
  \label{eq:pi_L}
\end{align}
and the momentum conjugate to the brane position is:
\begin{equation}
  p = \frac{\mu R_0^3 L_0^2(\dot{r}_0 + N_0^r)}
           {\sqrt{(N_0^t)^2 - L_0^2(\dot{r}_0 + N_0^r)^2}},
  \label{eq:p_brane}
\end{equation}
where $\mu/2\pi^2$ is the energy per unit volume of the brane and subscript $0$ denotes
evaluation at $r = r_0$.  The Hamiltonian form of the total action is:
\begin{equation}
  S = \int dt\!\left\{p\dot{r}_0
      + \int dr\!\left(\pi_L\dot{L} + \pi_R\dot{R}
      - N^t\mathcal{H}_t - N^r\mathcal{H}_r\right)\right\},
  \label{eq:S_Hamiltonian}
\end{equation}
where the Hamiltonian constraints are, in units $4G/3\pi = 1$
\citep{KoyamaSoda2000}:
\begin{align}
  \mathcal{H}_t &= \frac{4G}{3\pi}\!\left(\frac{\pi_L^2 L}{R^3}
                   - \frac{\pi_L\pi_R}{R^2}\right)
  \nonumber\\[2pt]
  &\quad - \frac{3\pi}{4G}\!\left[-R^2\!\left(\frac{R'}{L}\right)'
                   + LR\!\left(1 - \left(\frac{R'}{L}\right)^{\!2}\right)
                   + \frac{\Lambda_5}{3}LR^3\right]
  \nonumber\\[2pt]
  &\quad + \delta(r_0-r)\!\left(\frac{p^2}{L^2}+\mu^2 R_0^6\right)^{\!1/2},
  \label{eq:H_t}\\[6pt]
  \mathcal{H}_r &= -L\pi_L' + R'\pi_R - \delta(r_0-r)p.
  \label{eq:H_r}
\end{align}
The delta-function terms encode the brane energy-momentum; $\mathcal{H}_r = 0$ enforces
radial diffeomorphism invariance, and $\mathcal{H}_t = 0$ is the Hamiltonian constraint.

\subsection{Junction Conditions and Reduction to the Brane}
\label{sec:junction}

We impose $\mathbb{Z}_2$ symmetry across the brane by gluing two copies of the region $r\geq r_0$
along the brane.  Under this symmetry, $R$ and $\pi_R$ are continuous while $\pi_L$ and $R'$ may
jump.  Integrating the constraints~\eqref{eq:H_t}--\eqref{eq:H_r} across the brane yields the
junction conditions \citep{KoyamaSoda2000}:
\begin{equation}
  \Delta\pi_L = -\frac{p}{L_0},
  \qquad
  \Delta R' = -\frac{E}{R_0^2},
  \label{eq:junction}
\end{equation}
where $E = (p^2 + \mu^2 L_0^2 R_0^6)^{1/2}$ is the brane energy.

We impose the gauge conditions:
\begin{equation}
  L = 1,
  \qquad
  R\pi_R = 2\pi_L,
  \label{eq:gauge}
\end{equation}
which fixes the radial coordinate to be the proper distance from the brane and simplifies the
constraint algebra.  In this gauge the shift and lapse become $N^r = 0$ and $N^t = -R^2\dot{R}/\pi_L$.
Taking the rest frame of the brane ($p=0$), the junction condition implies $\xi_1 = \xi_2 \equiv \xi(t)$,
and solving the bulk constraints yields:
\begin{equation}
  \pi_R = 2R(r,t)\,\xi(t),
  \quad
  \pi_L = R(r,t)^2\,\xi(t),
  \quad
  R' = \sqrt{1 + \xi^2 + \frac{\Lambda_5 R^2}{6} - \frac{2M}{R^2}},
  \label{eq:bulk_solution}
\end{equation}
where $M$ is an integration constant encoding the mass of a possible Schwarzschild--AdS$_5$
black hole in the bulk.
The Hamiltonian formulation of brane-world gravity, including the ADM decomposition of the bulk and the analysis of junction conditions, has been studied extensively [Kovacs2006, Kraus1999]\citep{Kovacs2006,Kraus1999}.
\subsection{Effective Brane Action}
\label{sec:effective_action}

Substituting~\eqref{eq:bulk_solution} into the action and using~\eqref{eq:junction}, the
five-dimensional theory reduces to an effective action with a single degree of freedom, the brane
radius $R_0$ (which we identify with the scale factor $a$):
\begin{equation}
  S_{\rm eff} = \int dt\!\left\{P\dot{R}_0 - N^t\mathcal{H}_{\rm eff}\right\},
  \label{eq:S_eff}
\end{equation}
with the effective Hamiltonian constraint:
\begin{equation}
  \mathcal{H}_{\rm eff} = P^2
    + \left(\frac{9\pi^2}{4G_4^2}\right)R_0^2\!\left(1 - H_{\rm RS}^2 R_0^2\right),
  \label{eq:H_eff}
\end{equation}
where:
\begin{equation}
  G_4 = \frac{G_5\,k}{2} = \frac{\kappa_5^2 k}{16\pi},
  \qquad
  H_{\rm RS}^2 = \frac{V_0}{3}\!\left(1 + \frac{V_0}{2\lambda}\right),
  \label{eq:G4_HRS}
\end{equation}
$k = \sqrt{-\Lambda_5/(6\Mfive^3)}$ is the bulk curvature scale, and $V_0$ is the constant
energy density on the brane.  The quadratic correction $V_0^2/(2\lambda) = \rho^2/(2\lambda)$
arises \emph{dynamically} from the junction conditions~\eqref{eq:junction} and the bulk
solutions~\eqref{eq:bulk_solution}; it is not inserted by hand.

The classical equation of motion, obtained by setting $\mathcal{H}_{\rm eff} = 0$ and choosing
the lapse function appropriately, is:
\begin{equation}
  \left(\frac{\dot{R}_0}{R_0}\right)^{\!2} = -\frac{1}{R_0^2} + H_{\rm RS}^2,
  \label{eq:classical_eom}
\end{equation}
which reproduces the modified Friedmann equation with the quadratic
density correction.  This confirms that the effective brane action is the correct starting point
for quantization: the modified Friedmann equation is a \emph{derived} consequence of the
junction conditions, not an assumption.

\subsection{Canonical Quantization and the Wheeler--DeWitt Equation}
\label{sec:WdW_derivation}

Canonical quantization proceeds by promoting $P \to -i\hbar\,\partial/\partial R_0$ and imposing
$\hat{\mathcal{H}}_{\rm eff}\Psi(R_0) = 0$.  With the DeWitt factor ordering:%
\footnote{The DeWitt factor ordering $\hat{P}^2 \to -R_0^{-1}(\partial/\partial R_0)
  R_0(\partial/\partial R_0)$ preserves the
  symmetry $R_0\to -R_0$ and is the standard choice in minisuperspace quantum
  cosmology \citep{KoyamaSoda2000,DeWitt1967}.  Different orderings introduce subleading
  $\mathcal{O}(\hbar^2/a^2)$ corrections that do not affect the semiclassical results.}
\begin{equation}
  -\frac{1}{R_0}\frac{d}{dR_0}\!R_0\frac{d}{dR_0} + U_{RS}(R_0) = 0,
  \label{eq:WdW_full}
\end{equation}
with the effective potential, restoring the scale factor notation $a = R_0$ and dark-radiation
term $\mathcal{C}/a^2$ from a non-vanishing bulk mass $M$:
\begin{equation}
  \boxed{%
    U_{RS}(a) = a^2 - \frac{V_0}{3}\!\left(1 + \frac{V_0}{2\lambda}\right)a^4
                + \frac{\mathcal{C}}{a^2}.
  }
  \label{eq:U_RS_final}
\end{equation}
Written more explicitly, the RS potential separates into the four-dimensional GR baseline and
two structurally new terms:
\begin{align}
  U_{RS}(a,\phi)
  &= \underbrace{a^2 - \frac{\Lambda_{\rm eff}}{3}\,a^4}_{U_{GR}(a)}
     -\underbrace{\frac{\kappa_4^4\,\rho(\phi)^2}{6\lambda}\,a^6}_{
       \text{RS brane-energy correction}}
     +\underbrace{\frac{\mu\kappa_4^2}{a^2}}_{\text{dark radiation}},
  \label{eq:U_RS}
\end{align}
where $\Lambda_{\rm eff} = \kappa_4^2\rho/3$.  The RS-modified WdW equation~\eqref{eq:WdW_full}
is the central equation of this paper. 
Alternative approaches to quantum effects in braneworlds, such as the construction of the non-local quantum effective action, have also been developed in the literature. Our analysis, however, follows the canonical quantization route, which directly yields the Wheeler-DeWitt equation presented above.

\subsection{Structure of the Modified Potential and Classical Turning Point}

Four structural differences between $U_{RS}$ and $U_{GR}$ deserve articulation.
The $a^6$ correction (equivalently, the $\rho^2/\lambda$ term in~\eqref{eq:U_RS_final})
is always negative and narrows the classical turning point compared to the four-dimensional case.
The dark-radiation term $\mathcal{C}/a^2$ diverges at $a\to0$ with a sign that is a free
parameter: $\mathcal{C} > 0$ raises the potential barrier; $\mathcal{C} < 0$ reduces it.
The coefficient $\kappa_4^2 = \kappa_5^4\lambda/6$ connects the four-dimensional gravitational
coupling to the brane tension---all RS corrections scale with brane-tension combinations.
The fine-tuning condition $\Lambda_5 = -\lambda^2/(6\Mfive^3)$ is broken dynamically during
brane expansion, generating a density-dependent effective cosmological constant.

The classical turning point $a_0^{RS}$ defined by $U_{RS}(a_0^{RS}) = 0$ satisfies, for
$\mathcal{C}=0$ and constant $\rho$:
\begin{equation}
  a_0^{RS} \approx a_0^{GR}
  \left(1 - \frac{1}{4\lambda\kappa_4^2\,(a_0^{GR})^2}\right)
  + \mathcal{O}(\lambda^{-2}),
  \label{eq:a0RS}
\end{equation}
where $a_0^{GR} = (3/\Lambda_{\rm eff})^{1/2}$.  The RS turning point is always smaller,
confirming that the RS geometry narrows the quantum barrier.

\subsection{The RS1 Static Solution and Mass Hierarchy}
\label{sec:RS_static}

The RS1 static solution is the warped metric:
\begin{equation}
  ds_5^2 = e^{-2k|y|}\eta_{\mu\nu}dx^\mu dx^\nu + dy^2,
  \label{eq:RS_metric_static}
\end{equation}
with $k = \sqrt{-\Lambda_5/(6\Mfive^3)}$.
The four-dimensional Planck mass is obtained by integrating the five-dimensional action over the
extra dimension \citep{RS1}:
\begin{equation}
  \Ppl^2 = \frac{\Mfive^3}{k}\!\left(1-e^{-2k\pi r_c}\right)
         \approx \frac{\Mfive^3}{k} \quad (kr_c \gg 1),
  \label{eq:Mpl_RS}
\end{equation}
where the approximation is valid for $kr_c \approx 11$ as found below.  The distinction
between the fundamental five-dimensional scale $\Mfive$ and the effective four-dimensional
scale $\Ppl$ is essential: $\Mfive$ sets the scale of quantum gravity in the bulk, while
$\Ppl$ is the effective scale observed on the brane.%
\footnote{Equation~\eqref{eq:Mpl_RS} follows from $\Ppl^2 = 2\Mfive^3\int_0^{\pi r_c}
  e^{-2ky}\,dy = (\Mfive^3/k)(1-e^{-2k\pi r_c})$, obtained by substituting the warp
  factor~\eqref{eq:RS_metric_static} into the dimensionally reduced Einstein--Hilbert action
  and identifying the coefficient of the four-dimensional Ricci scalar.}

A field confined to the visible brane at $y = \pi r_c$ has its mass scaled by the warp factor:
\begin{equation}
  M_{\rm visible} = e^{-k\pi r_c}\,M_{\rm fundamental}.
  \label{eq:warp_scaling}
\end{equation}
Setting $M_{\rm fundamental} \sim \Ppl$ and $M_{\rm visible} = M_{\rm weak}$:
\begin{equation}
  \frac{M_{\rm weak}}{\Ppl} = e^{-k\pi r_c}.
  \label{eq:hierarchy}
\end{equation}
With $M_{\rm weak}/\Ppl = 10^{-15}$ one finds:
\begin{equation}
  k\pi r_c = 15\ln 10 \approx 34.54
  \implies kr_c \approx 10.99 \simeq 11,
  \label{eq:krc_numerical}
\end{equation}
so that with $k \sim 0.1\,\Mfive \sim 2.4\times10^{17}$~GeV the interbrane separation is
$r_c \approx 1.46\times10^{-17}~\text{GeV}^{-1} \approx 2.9\times10^{-32}$~m---two orders
of magnitude above the Planck length, yet geometrically sufficient to compress the full
$10^{15}$ hierarchy into a single exponential.

\begin{figure}[htbp]
    \centering
    \includegraphics[width=1\textwidth]
        {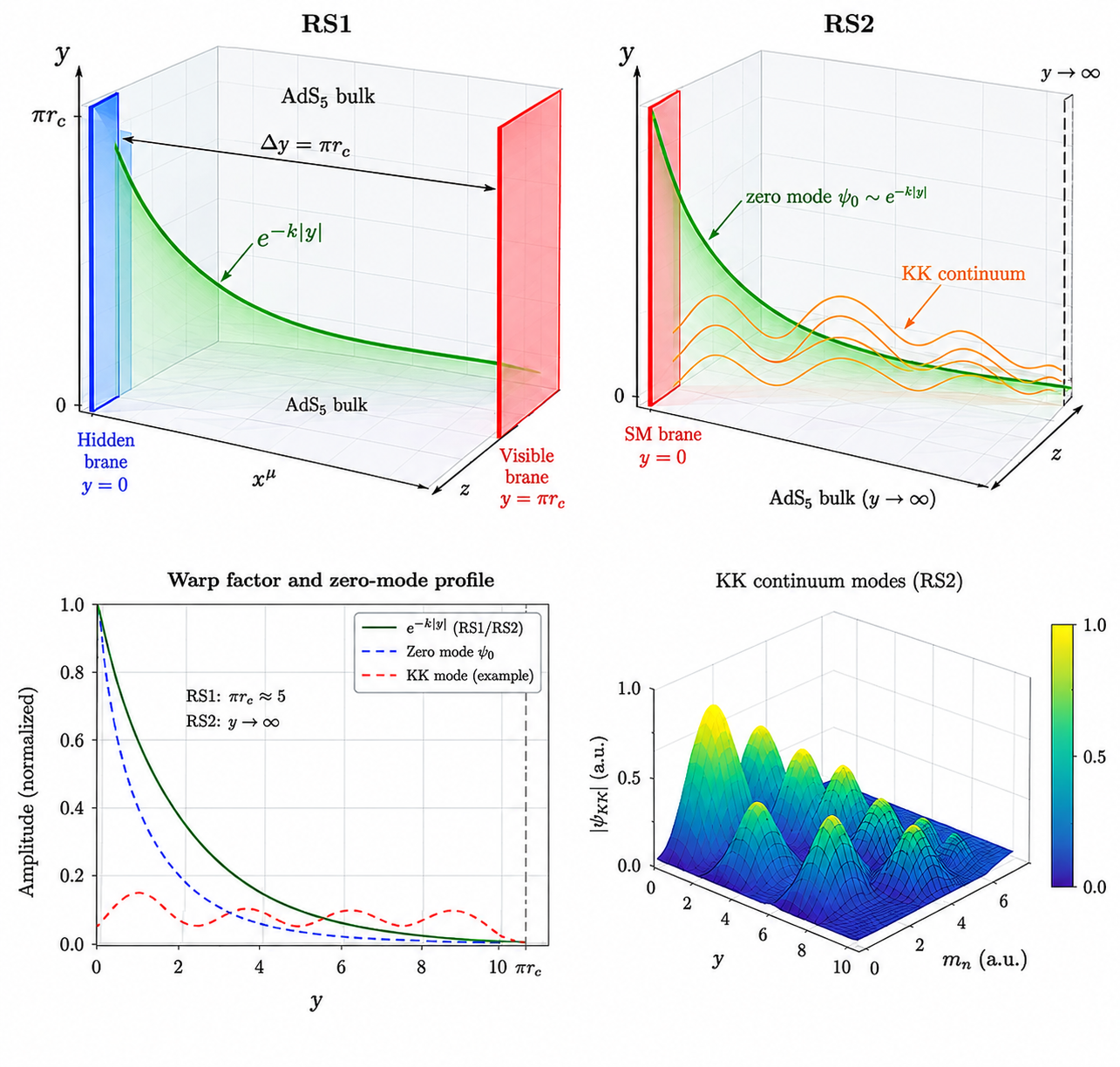}
    \caption{%
        Five-dimensional geometry of the Randall--Sundrum (RS) models.
        \textbf{Left (RS1):} two 3-branes, the hidden brane at
        $y=0$ and the visible brane at $y=\pi r_c$, are separated
        by a finite interval in the AdS$_5$ bulk.
        The exponential warp factor $e^{-k|y|}$ generates a hierarchy
        between the fundamental and effective mass scales;
        for $kr_c\simeq 11$, the suppression factor
        $e^{-k\pi r_c}$ is of order $10^{-15}$.
        \textbf{Right (RS2):} a single brane at $y=0$ is embedded in
        a non-compact AdS$_5$ bulk extending toward $y\to\infty$.
        Four-dimensional gravity is localized on the brane by the
        normalizable graviton zero mode, whose profile is proportional
        to $e^{-k|y|}$ in the schematic representation.
        The continuum of Kaluza--Klein modes produces corrections to
        Newtonian gravity; in the long-distance regime $kr\gg1$,
        their relative magnitude scales as $1/(k^2r^2)$.
    }
    \label{fig:RS_geometry}
\end{figure}

Figure~\ref{fig:RS_geometry} illustrates the five-dimensional geometry of both RS models.
\footnote{%
While our cosmological analysis uses the RS2 setup (a single 
brane in an infinite AdS$_5$ bulk), it is instructive to recall 
the mass hierarchy generated in the RS1 two-brane model, as 
this provides the original motivation for the RS framework.
In the RS2 setup used in this paper, the bulk extends to 
$y \to \infty$, and the four-dimensional Planck mass is
\begin{equation}
  \Ppl^2 = \frac{\Mfive^3}{k},
  \label{eq:RS2_Planck}
\end{equation}
which is the RS2 analogue of the RS1 relation. The mass 
hierarchy in RS1 is thus a separate phenomenological feature, 
not essential to the cosmological analysis of this paper.}

\newpage
\subsection{Assumptions, Limitations, and Validity of the Effective Quantum Cosmology Approach}
\label{sec:assumptions}

The approach of Sections~\ref{sec:ADM_5D}--\ref{sec:WdW_derivation} rests on three assumptions
that we now state \\explicitly.

\textbf{Assumption~1: Effective mini-superspace reduction.}  We truncate superspace to two
degrees of freedom, the scale factor $a$ and the inflaton $\phi$, discarding all inhomogeneous
perturbation modes.  This is justified in the super-horizon regime and is the same approximation
used in all foundational works on quantum cosmology
\citep{HartleHawking1983,Vilenkin1982,KoyamaSoda2000}.\footnote{%
The minisuperspace truncation is justified whenever the 
wavelengths of interest are larger than the Hubble radius, 
$k \ll aH$. In this regime, the inhomogeneous modes are 
frozen and their backreaction on the homogeneous background is 
negligible; the WdW equation on minisuperspace therefore captures 
the leading semiclassical dynamics. The inclusion of 
inhomogeneous modes would generate an infinite tower of 
harmonic-oscillator corrections to the WdW equation and is 
beyond the scope of the present work.}

\textbf{Assumption~2: Semiclassical bulk backreaction.}  The effective action~\eqref{eq:S_eff}
is obtained by treating the bulk classically---integrating out bulk degrees of freedom at the level of the Israel junction conditions projected onto the brane \citep{Shiromizu2000}  This is valid when the bulk is near its
AdS$_5$ ground state and when the brane is far from the bulk Cauchy horizon.  As
\citep{KoyamaSoda2000} showed, when the bulk is exactly AdS$_5$ ($M=0$) the resulting WdW
equation and wave function coincide with the standard four-dimensional results; deviations
appear only when the bulk deviates from AdS$_5$ (through the dark-radiation constant
$\mathcal{C}$, or through a Schwarzschild--AdS$_5$ bulk).
\\Our results are therefore valid in the semiclassical regime $a \gtrsim a_0^{RS}$, away from the
deep quantum region.\footnote{%
The classical treatment of the bulk is justified by the 
AdS/CFT correspondence: the bulk theory is dual to a CFT with 
$N_{\rm RS}^2 = 4\pi^2 M_5^3/k^3$ degrees of freedom, and the 
loop expansion of the bulk gravity is an expansion in 
$1/N_{\rm RS}^2$. For $k/M_5 \simeq 0.2$ one finds 
$N_{\rm RS}^2 \simeq 5\times 10^3$, so that $1/N_{\rm RS}^2 \sim 
2\times 10^{-4}$; the leading classical saddle used here is 
therefore an excellent approximation. The bulk Cauchy horizon 
remains regular for $M = 0$; deviations for $M \neq 0$ are 
encoded in the dark-radiation constant $\mathcal{C}$.}

\textbf{Assumption~3: Gauge choice and factor ordering.}  The gauge conditions $L=1$,
$R\pi_R = 2\pi_L$ in~\eqref{eq:gauge} simplify the constraint algebra.  The covariant
Lagrangian that yields the modified Friedmann equation is not unique in general, and
alternative formulations may lead to different factor-ordering ambiguities in the quantization
procedure.  We adopt the DeWitt factor ordering ($\xi=0$) for definiteness; other orderings
introduce corrections of order $\mathcal{O}(\hbar^2/a^2)$ that are subleading at the semiclassical level.

\textbf{Validity domain.}  Our results are valid in the regime $a \gtrsim a_0^{RS}$ (semiclassical),
$\rho \ll \lambda$ (away from the brane-tension limit), and $H \ll \Mfive$ (sub-Planckian bulk
energies).  Outside this regime, a full quantum treatment of the five-dimensional bulk geometry
would be required.

\subsection*{RS Correction to the Tunneling Exponent}

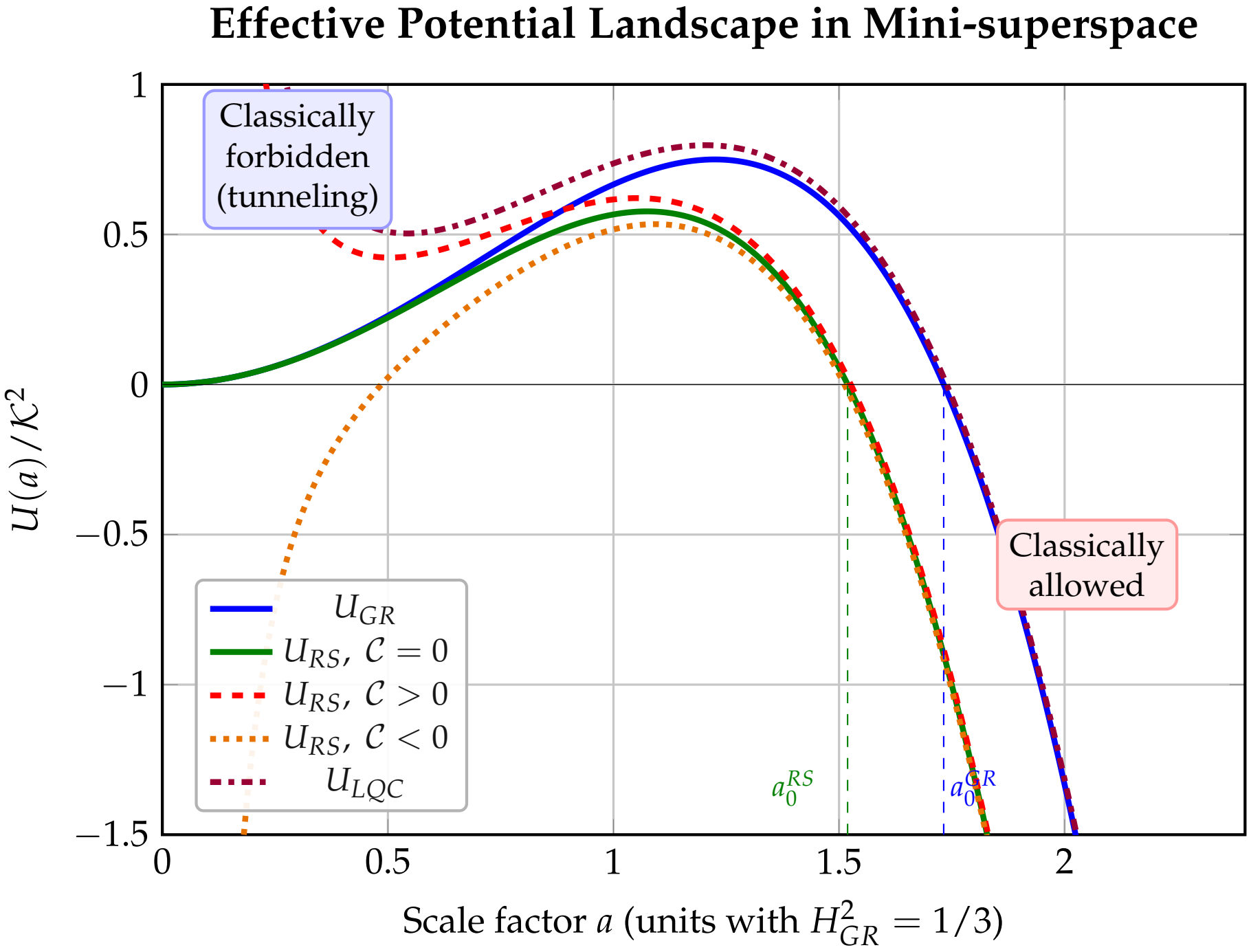
\begin{figure}[H]
\centering
\begin{tikzpicture}
\begin{axis}[
  width  = 0.75\textwidth,
  height = 0.55\textwidth,
  xlabel = {Scale factor $a$ (units with $H_{GR}^2=1/3$)},
  ylabel = {$U(a)/\mathcal{K}^2$},
  xmin = 0,   xmax = 2.4,
  ymin = -1.5, ymax = 1.0,
  thick,
  grid = both,
  grid style          = {line width=0.3pt, draw=gray!25},
  major grid style    = {line width=0.6pt, draw=gray!45},
  legend pos          = south west,
  legend style        = {font=\small, fill=white, fill opacity=0.92,
                          draw=gray!60, rounded corners=2pt},
  title               = {\textbf{Effective Potential Landscape in Mini-superspace}},
  title style         = {font=\large\bfseries},
  every axis plot/.append style = {line width=1.6pt},
  xtick = {0,0.5,...,2.0},
  ytick = {-1.5,-1.0,...,1.0},
]
  \addplot[blue, domain=0:2.4, samples=300] { x^2 - x^4/3 };
  \addlegendentry{$U_{GR}$}
  
  \addplot[green!50!black, domain=0:2.4, samples=300] 
    { x^2 - 1.3*x^4/3 };
  \addlegendentry{$U_{RS},\;\mathcal{C}=0$}
  
  \addplot[red, dashed, domain=0.15:2.4, samples=300] 
    { x^2 - 1.3*x^4/3 + 0.05/x^2 };
  \addlegendentry{$U_{RS},\;\mathcal{C}>0$}
  
  \addplot[orange!90!black, dotted, domain=0.15:2.4, samples=300] 
    { x^2 - 1.3*x^4/3 - 0.05/x^2 };
  \addlegendentry{$U_{RS},\;\mathcal{C}<0$}
  
  \addplot[purple!80!black, dash dot, domain=0.15:2.4, samples=300] 
    { x^2 - x^4/3 + 0.07/x^2 };
  \addlegendentry{$U_{LQC}$}
  
  \addplot[black, very thin, domain=0:2.4] {0};
  
  \draw[blue,  thin, dashed] (axis cs:1.732,-1.5) -- (axis cs:1.732,0);
  \draw[green!50!black, thin, dashed] (axis cs:1.519,-1.5) -- (axis cs:1.519,0);
  
  \node[blue,   above, font=\footnotesize] at (axis cs:1.80,-1.45) {$a_0^{GR}$};
  \node[green!50!black, above, font=\footnotesize] at (axis cs:1.40,-1.45) {$a_0^{RS}$};
  
  \node[align=center, font=\small, fill=blue!8, rounded corners=3pt,
        draw=blue!40] at (axis cs:0.3,0.75)
    {Classically\\forbidden\\(tunneling)};
  \node[align=center, font=\small, fill=red!8, rounded corners=3pt,
        draw=red!40] at (axis cs:2.05,-0.60)
    {Classically\\allowed};
\end{axis}
\end{tikzpicture}
\caption{Effective potentials $U(a)/\mathcal{K}^2$ in the WdW equation 
for a closed de~Sitter brane universe, in units where $H_{GR}^2=1/3$ 
($H_{GR}^2=\rho_0/3\Ppl^2$). The four-dimensional baseline 
$U_{GR}=a^2-a^4/3$ (blue, solid) has turning point 
$a_0^{GR}=\sqrt{3}\simeq1.73$. The RS potential for $\rho_0/2\lambda=0.3$ 
and $\mathcal{C}=0$ (green, solid) has $H_{RS}^2=1.3/3$ and the turning 
point moved inward to $a_0^{RS}=(1.3/3)^{-1/2}\simeq1.52$, narrowing the 
barrier. A positive dark-radiation constant $\mathcal{C}>0$ (red, dashed) 
lowers the potential at small $a$; $\mathcal{C}<0$ (orange, dotted) 
raises it. The LQC repulsive term $\sim\gamma^2\lpl^4/a^2$ (purple, 
dash-dot) replaces the classical singularity with a quantum bounce. 
The shaded region is the classically forbidden zone where tunneling 
occurs.}
\label{fig:potentials}
\end{figure}

The tunneling amplitude through $U_{RS}(a)$ is:
\begin{equation}
  |T_{RS}|^2 \sim \exp\!\left(-2\int_0^{a_0^{RS}}\!\!da\,\sqrt{U_{RS}(a)}\right).
  \label{eq:T_RS}
\end{equation}
Expanding around the GR baseline:
\begin{align}
  \delta\ln|T_{RS}|^2
  &\approx
   +\int_0^{a_0^{GR}}\!\! da\,
   \frac{\kappa_4^4\rho^2 a^6/(6\lambda) - \mathcal{C}\kappa_4^2/a^2}
        {2\sqrt{U_{GR}(a)}}
   + \mathcal{O}(\lambda^{-2}).
  \label{eq:delta_exponent}
\end{align}
For $\mathcal{C}=0$ this is positive---the RS correction \emph{increases} the tunneling
probability relative to four-dimensional GR.  Figure~\ref{fig:potentials} displays $U_{GR}$,
$U_{RS}$, and the LQC-corrected potential.

\section{Exact Correspondences Between Boundary Conditions and RS }
\label{sec:correspondence}

The mapping between four-dimensional quantum cosmological boundary conditions
and five-dimensional RS dynamics operates at three structurally distinct levels.
We develop each in sequence.

The \textbf{Euclidean path-integral level} is the most fundamental.
The Hartle--Hawking integral~\eqref{eq:HH_PI} generalizes to five dimensions as:
\begin{equation}
  \Psi_{HH}^{RS}[h_{ij},\phi_b]
  = \int_{\rm compact}\!\!\mathcal{D}[G_{AB}]\,\mathcal{D}[\phi]\;
    e^{-S_E^{(5)}[G,\phi]/\hbar},
  \label{eq:HH_RS_5D}
\end{equation}
summed over compact Euclidean five-geometries with a closed brane and no
initial boundary in the bulk.  The simplest saddle point corresponds to two balls of
Euclidean AdS$_5$ joined together along a round $S^4$ brane---precisely the geometry
studied by \Citep{HawkingHertogReall2000}.  The no-boundary condition demands that the
Euclidean bulk be smooth and compact with the brane shrinking to a point at the
Euclidean south pole.  The correspondence is:
\begin{equation}
  \underbrace{\text{compact } S^4}_{\text{HH saddle, 4D}}
  \;\longleftrightarrow\;
  \underbrace{\text{compact Eucl.\ AdS}_5 + \text{closed }S^4\text{ brane}}_{\text{HH saddle, RS/5D}}.
  \label{eq:HH_RS_saddle}
\end{equation}
The Euclidean action of the five-dimensional RS saddle is:
\begin{equation}
  S_E^{RS} = -\frac{24\pi^2\Mfive^3}{H^4}\cdot
             f\!\left(\frac{\lambda}{\Mfive^3 H}\right),
  \label{eq:SE_RS}
\end{equation}
where $H$ is the de~Sitter Hubble rate on the brane and $f(x)\to 1$ as $x\to 0$
(recovering the four-dimensional result $S_E = -24\pi^2\Ppl^2/H^2$).
Vilenkin's tunneling condition, applied to the RS path integral, maps to brane nucleation
in the AdS$_5$ bulk formally identical to vacuum bubble nucleation
\citep{Coleman1980} with probability $P_V^{RS} \sim \exp(-2|S_E^{RS}|/\hbar)$.
The creation of an inflating brane-world from nothing, including the role of bulk black holes, has been analyzed in \citep{GarrigaSasaki2000}
The central statement of this section is that the WKB exponent 
of the WdW equation derived in Sec.~3.4 is exactly the Euclidean 
action of this saddle.

\begin{Proposition}[WKB exponent and five-dimensional instanton]
\label{prop:WKB_instanton}
For $C = 0$, the WKB tunneling exponent of the WdW equation 
derived in Section~\ref{sec:WdW_derivation} equals the Euclidean action of the compact 
five-dimensional instanton:
\begin{equation}
  2S_E^{\rm RS} = \frac{|S_E^{\rm RS}|}{\hbar},
  \label{eq:WKB_instanton_relation}
\end{equation}
so that
\begin{equation}
  P_{\rm HH}^{\rm RS} = \exp\!\left(+\frac{|S_E^{\rm RS}|}{\hbar}\right),
  \qquad
  P_V^{\rm RS} = \exp\!\left(-\frac{|S_E^{\rm RS}|}{\hbar}\right).
  \label{eq:probabilities_instanton}
\end{equation}
\end{Proposition}

\begin{proof}
By the Euclidean action derived in Section~\ref{sec:correspondence} and the kinetic 
normalization $\mathcal{K}_5 = 2c_5 f/\sigma$ defined in 
Section~\ref{sec:WdW_derivation}, we have
\begin{equation}
  2S_E^{\rm RS} = \frac{8\pi^2 M_4^2}{\hbar H^2} 
  = \frac{8\pi^2 M_5^3 f}{\sigma H^2 \hbar}.
\end{equation}
With $\sigma = k\coth y_0$ and $H = k/\sinh y_0$, this equals
\begin{equation}
  \frac{8\pi^2 M_5^3}{\hbar k^3} f \sinh^2 y_0 \tanh y_0.
\end{equation}
From the definition of $f$ in Section~\ref{sec:WdW_derivation}, 
$f\sinh^2 y_0 \tanh y_0 = \sinh y_0 \cosh y_0 - y_0$, which is 
precisely the expression for $|S_E^{\rm RS}|$ obtained in 
Section~\ref{sec:correspondence}. Hence the identity holds.
\end{proof}

For $H \ll k$, expanding the Euclidean action obtained in 
Section~\ref{sec:correspondence} gives
\begin{equation}
  |S_E^{\rm RS}| = \frac{8\pi^2 M_P^2}{H^2} 
  - N_{\rm RS}^2\left[2\ln\frac{2k}{H} - 1\right] 
  + \mathcal{O}\!\left(N_{\rm RS}^2 \frac{H^2}{k^2}\right),
  \label{eq:log_expansion}
\end{equation}
where
\begin{equation}
  N_{\rm RS}^2 = \frac{4\pi^2 M_5^3}{k^3}
  \label{eq:N_RS}
\end{equation}
is the central charge of the dual CFT~\citep{HawkingHertogReall2000}. The 
first term is the four-dimensional result $8\pi^2 M_P^2/H^2$; 
the correction is negative, so that at fixed Hubble rate the RS 
geometry enhances the Vilenkin weight and reduces the 
Hartle--Hawking one.

At the AdS/CFT level, the RS2 brane at position $y_0$ is 
holographically dual to a four-dimensional CFT with a UV 
cutoff $\Lambda_{UV} \sim \Mfive e^{-k y_0}$. The 
cosmological wave function on the brane is identified with 
the CFT partition function:
\begin{equation}
  \Psi_{\rm brane}[h_{ij}] = Z_{\rm CFT}[h_{ij}; \Lambda_{UV}].
  \label{eq:AdSCFT}
\end{equation}
This identification has three consequences for our analysis:
\begin{enumerate}
\item The no-boundary Euclidean path integral over bulk 
      geometries is dual to the CFT path integral over field 
      configurations on the boundary, providing a non-perturbative 
      definition of $\Psi_{\rm HH}$;
\item Vilenkin's outgoing-mode condition corresponds to a 
      specific RG-flow state of the CFT, defined by purely 
      outgoing modes in the flow;
\item The phase entropy $S_\theta$ can be interpreted 
      holographically as a measure of the entanglement between 
      UV and IR degrees of freedom in the dual CFT.
\end{enumerate}
The Wheeler-DeWitt equation has also been discussed in the context of the AdS/CFT correspondence, where it is proposed to generate the holographic RG flow \citep{Ueno2003}.
This holographic interpretation strengthens the three-level 
correspondence summarized in Table~\ref{tab:correspondences} records the complete three-level mapping  and provides a non-perturbative framework for the phase-memory proposal.

\begin{table}[htbp]
\centering
\small
\caption{Complete correspondence between four-dimensional quantum cosmological
proposals, five-dimensional RS dynamics, and AdS/CFT holographic dual.
Entries marked $\star$ are derived in the present work; entries marked $\dagger$ follow
from \Citep{HawkingHertogReall2000} or \citep{KoyamaSoda2000} as indicated.}
\label{tab:correspondences}
\renewcommand{\arraystretch}{1.35}
\setlength{\tabcolsep}{4pt}
\begin{tabularx}{\textwidth}{>{\raggedright\arraybackslash}p{2.6cm}
                              >{\centering\arraybackslash}X
                              >{\centering\arraybackslash}X
                              >{\centering\arraybackslash}X}
\toprule
\textbf{Concept} & \textbf{HH (4D)} & \textbf{Vilenkin (4D)} & \textbf{RS / AdS/CFT} \\
\midrule
Origin & No-boundary compact $S^4$ & Quantum tunnel from $a=0$ & Brane nucleation in AdS$_5$ \\[2pt]
Euclidean saddle & Round $S^4$ & $O(4)$ instanton & Compact Eucl.\ AdS$_5$ with $S^4$ brane$^\dagger$ \\[2pt]
Wave-function exponent & $e^{+|S_E|/\hbar}$ & $e^{-|S_E|/\hbar}$ & $e^{\pm|S_E^{RS}|/\hbar}$, modified by $f(\lambda/\Mfive^3H)^\star$ \\[2pt]
Preferred $\Lambda$ & Large & Small & Shifted by brane tension$^\star$ \\[2pt]
Time emergence & WKB phase, $a>a_0$ & Post-nucleation WKB & Induced from $y$-coordinate on brane$^\star$ \\[2pt]
AdS/CFT dual & $Z_{CFT}$ (no-boundary state)$^\dagger$ & $Z_{CFT}$ (tunneling state) & CFT with UV cutoff $\propto e^{-ky_0}$$^\dagger$ \\[2pt]
Big Bounce mechanism & Time-symmetric WdW propagation & New tunnel per cycle & Brane collision in 5D bulk$^\star$ \\[2pt]
Classical memory & Erased at bounce & Erased at bounce & Erased at brane collision$^\star$ \\[2pt]
Quantum memory & Phase $\theta[\Psi_{HH}]$$^\star$ & Phase $\theta[\Psi_V]$$^\star$ & Phase $\theta$ + Weyl tensor modes$^\star$ \\
\bottomrule
\end{tabularx}
\end{table}

\section{The Problem of the Beginning of Time and Its Resolution}
\label{sec:time}

Time does not enter the WdW equation.  This is an irresistible consequence of
diffeomorphism invariance, which promotes the Hamiltonian of general relativity to a constraint
$\mathcal{H}=0$ rather than a generator of evolution in some pre-existing background time
\citep{DeWitt1967,Isham1993}.  The WdW equation is timeless in the most literal sense: no
derivative $\partial/\partial t$ appears, and the wave function $\Psi[h_{ij},\phi]$ does not
carry an explicit time label.  Time must be recovered as a derivative concept---a function of
the dynamical variables themselves.

The WKB mechanism achieves this recovery \citep{Banks1985,Zeh1986,Kiefer2007}.  In the
classically allowed region ($a > a_0$), the wave function oscillates rapidly:
$\Psi \approx A\,e^{i\SCL/\hbar}$.  The phase $\SCL(a,\phi)$ satisfies the classical
Hamilton--Jacobi equation, and equation~\eqref{eq:WKB_time} defines a vector field on
minisuperspace whose integral curves are the classical Friedmann solutions; the parameter
along these curves is cosmic time $t$.

Three mechanisms for time emergence follow from this analysis.  In the Hartle--Hawking case, the
Euclidean-to-Lorentzian transition at $a = a_0$ is geometrically smooth: the analytic
continuation $\tau \to it$ converts the round $S^4$ (Euclidean) into a de~Sitter hyperboloid
(Lorentzian) without any singular intermediate state.  In the Vilenkin case, the transition is
discontinuous in classical terms, and time appears sharply after the nucleation.  In the RS
case, a third mechanism is available: the position $y$ of the brane in the fifth dimension
serves as a York time variable \citep{York1972,Anderson2005}, and
$\tau_{\rm brane} = \int dy\,\sqrt{G_{55}(y)}$ constitutes the four-dimensional cosmic time.
Time on the brane is motion in the extra dimension---a concrete geometric realization of
temporal emergence from a higher-dimensional, essentially static, bulk geometry.

\begin{figure}[htbp]
    \centering
    \includegraphics[width=0.65\textwidth]
        {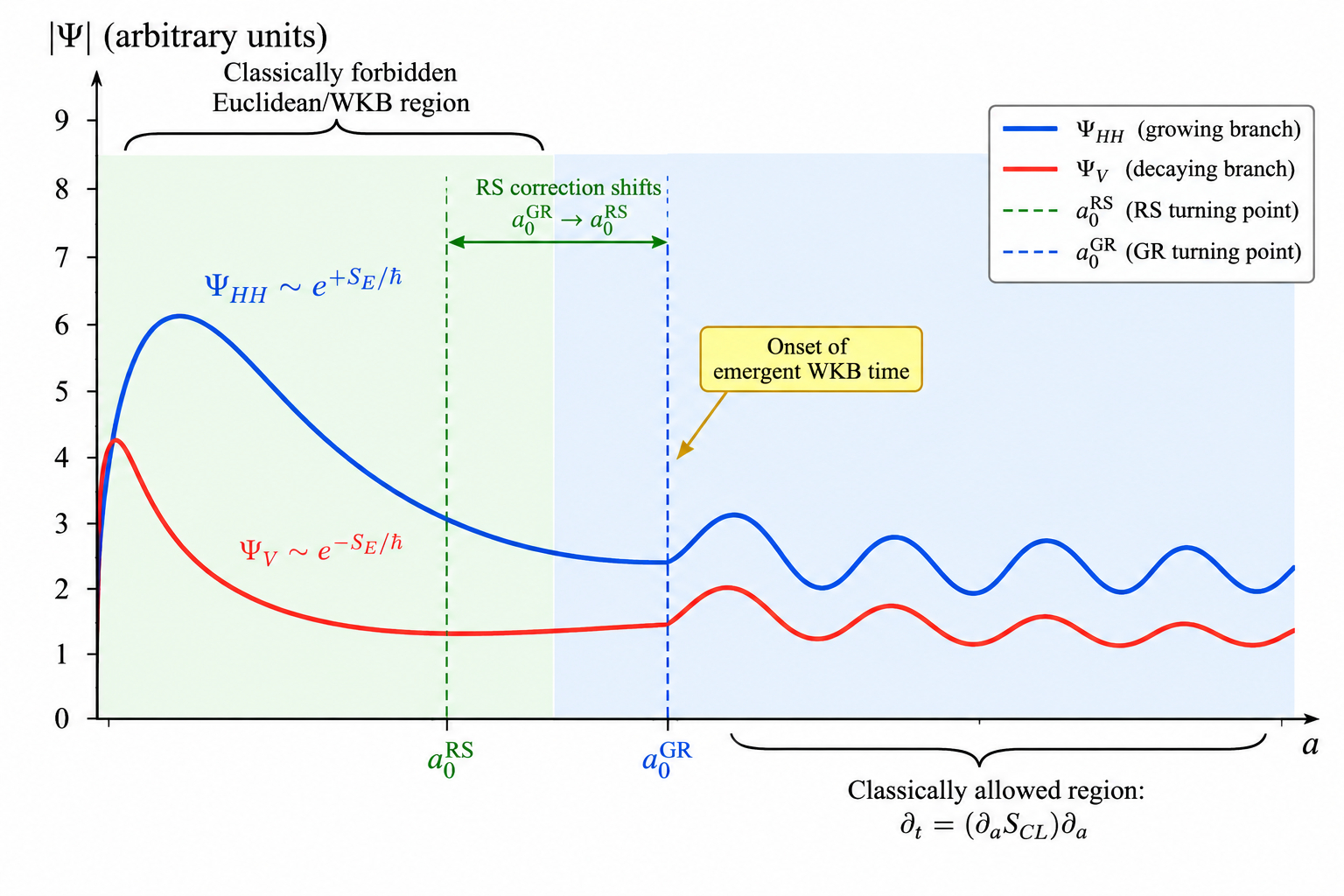}
    \caption{%
        Schematic representation of the Wheeler--DeWitt wave functions
        in the closed FLRW minisuperspace, based on
        Eqs.~\eqref{eq:PsiHH}--\eqref{eq:PsiV}.
        The Hartle--Hawking (blue) and Vilenkin (red) prescriptions
        correspond to distinct semiclassical wave-function branches,
        with Euclidean/WKB behavior in the classically forbidden region
        and oscillatory behavior in the classically allowed region.
        The turning points $a_0^{\rm GR}$ and $a_0^{\rm RS}$ identify
        the boundaries of these regions in the general-relativistic
        and Randall--Sundrum (RS)-corrected descriptions, respectively.
        The RS correction shifts the turning point to
        $a_0^{\rm RS}<a_0^{\rm GR}$, as indicated by the green arrow,
        thereby reducing the classically forbidden interval.
        The onset of emergent WKB time is indicated near the transition
        to the classically allowed regime, where the semiclassical
        relation
        $\partial_t=(\partial_a S_{\rm CL})\,\partial_a$
        applies.
        For $\mathcal{C}=0$, the corresponding change in the tunneling
        exponent follows from the RS-modified semiclassical action
        in Eq.~\eqref{eq:delta_exponent}.
    }
    \label{fig:WKB}
\end{figure}

Figure~\ref{fig:WKB} illustrates the WKB transition and the birth of time for both boundary
\\conditions.

\section{Wave-Function ``Collapse'' and the Big Bounce}
\label{sec:bounce}

Collapse requires an observer.  The universal wave function does not collapse---it evolves,
unitarily, according to the WdW equation.  What appears to be collapse, from the vantage of an
internal observer, is \emph{decoherence} \citep{Zurek2003,Joos2003,Zeh1970}: entanglement
between large-scale geometry and short-wavelength perturbations suppresses off-diagonal
elements of the reduced density matrix:
\begin{equation}
  \rho_{\rm red}[h,h']
  = \int\!\mathcal{D}[\phi_e]\;\Psi[h,\phi_e]\,\Psi^*[h',\phi_e]
  \;\xrightarrow{\text{decoherence}}\;
  |\mathcal{A}[h]|^2\;\delta[h - h_{\rm cl}].
  \label{eq:decoherence}
\end{equation}
Three candidate mechanisms for the cosmological bounce are physically distinct.
The \textbf{decoherence mechanism} \citep{HalliwellHawking1985,Zurek2003} produces an effective
classical geometry from the WdW wave function without any singular bounce event.
The \textbf{Penrose objective-reduction} mechanism \citep{Penrose1996} posits non-unitary state
reduction at Planckian density, with reduction time $\tau_{OR} \sim \tpl$ at $\Delta\rho \sim \Ppl^4$.
In the RS framework, the \textbf{brane-collision mechanism} \citep{Steinhardt2002,Khoury2001}
is the most physically transparent: two branes collide in AdS$_5$, generating a hot plasma that
reheats the universe.  The wave function of the two-brane system propagates through the collision
unitarily:
\begin{equation}
  \Psi_{\rm after}[a, \phi] = \hat{U}_{\rm bounce}\,\Psi_{\rm before}[a,\phi],
  \qquad
  \hat{U}_{\rm bounce}^\dagger\,\hat{U}_{\rm bounce} = \mathds{1}.
  \label{eq:bounce_unitary}
\end{equation}

\begin{figure}[htbp]
\centering
\begin{tikzpicture}[scale=0.63,>=Stealth]
  \def\W{5.5}
  \def\H{8.5}
  \def\half{4.25}

  \fill[blue!8]   (0,0)         rectangle (\W, \half-0.6);
  \fill[yellow!25](0,\half-0.6) rectangle (\W, \half+0.6);
  \fill[red!8]    (0,\half+0.6) rectangle (\W, \H);

  \draw[thick,decorate,decoration={snake,amplitude=1.8pt,segment length=4pt}]
    (0,\half-0.6) -- (\W,\half-0.6);
  \draw[thick,decorate,decoration={snake,amplitude=1.8pt,segment length=4pt}]
    (0,\half+0.6) -- (\W,\half+0.6);

  \draw[thick] (0,0) -- (0,\H);
  \draw[thick] (\W,0) -- (\W,\H);

  \foreach \y in {0.5,1.1,1.7,2.3,2.9,3.4}{
    \draw[->,blue!70!black,thick] (0.4,\y) -- (\W-0.4,\y);
  }
  \node[blue!80!black,font=\scriptsize,align=center] at (\W/-2, 1.5)
    {Contracting epoch\\$\Psi_{\rm before}[a,\phi]$};

  \foreach \y in {5.0,5.6,6.2,6.8,7.4,8.0}{
    \draw[->,red!70!black,thick] (0.4,\y) -- (\W-0.4,\y);
  }
  \node[red!80!black,font=\scriptsize,align=center] at (\W/-2.9, 7.5)
    {Expanding epoch\\$\Psi_{\rm after}[a,\phi]$};

  \node[font=\scriptsize,align=center] at (\W/2,\half)
    {Quantum-gravity bounce\\$\hat{U}_{\rm bounce}\Psi_{\rm before}=\Psi_{\rm after}$};

  \draw[->,red!80!black,very thick,dashed,line width=1.0pt]
    (\W+0.3,2.8) to[out=90,in=-90] (\W+0.3,5.4);
  \node[right,red!70!black,font=\tiny,align=center] at (\W+0.3,4.1)
    {CMB,\\GWs,\\thermal\\relics:\\ERASED};

  \draw[->,green!60!black,very thick,line width=1.3pt]
    (\W+1.8,2.8) to[out=90,in=-90] (\W+1.8,5.4);
  \node[right,green!50!black,font=\tiny,align=center] at (\W+1.8,4.1)
    {Phase $\theta[\Psi]$,\\entanglement:\\PRESERVED\\(unitary)};

  \node[blue!70!black,font=\scriptsize,rotate=90] at (-0.5,\half/2)
    {Pre-bounce};
  \node[red!70!black,font=\scriptsize,rotate=90] at (-0.5,{\half+(\H-\half)/2})
    {Post-bounce};
  \node[font=\scriptsize,rotate=90] at (-0.5,\half)
    {QG epoch};
\end{tikzpicture}
\caption{Information channels across the quantum bounce.
Classical channels---CMB, gravitational waves, thermal relics, Weyl entropy---are erased
(red dashed arrow) because the geometric substrate that carries them ceases to exist.
The phase $\theta[h_{ij},\phi]=\arg(\Psi)$ and quantum-entanglement structure of $\Psi$
propagate unitarily through the bounce (green arrow) under $\hat{U}_{\rm bounce}$,
constituting the sole surviving pre-geometric memory channel.}
\label{fig:bounce}
\end{figure}
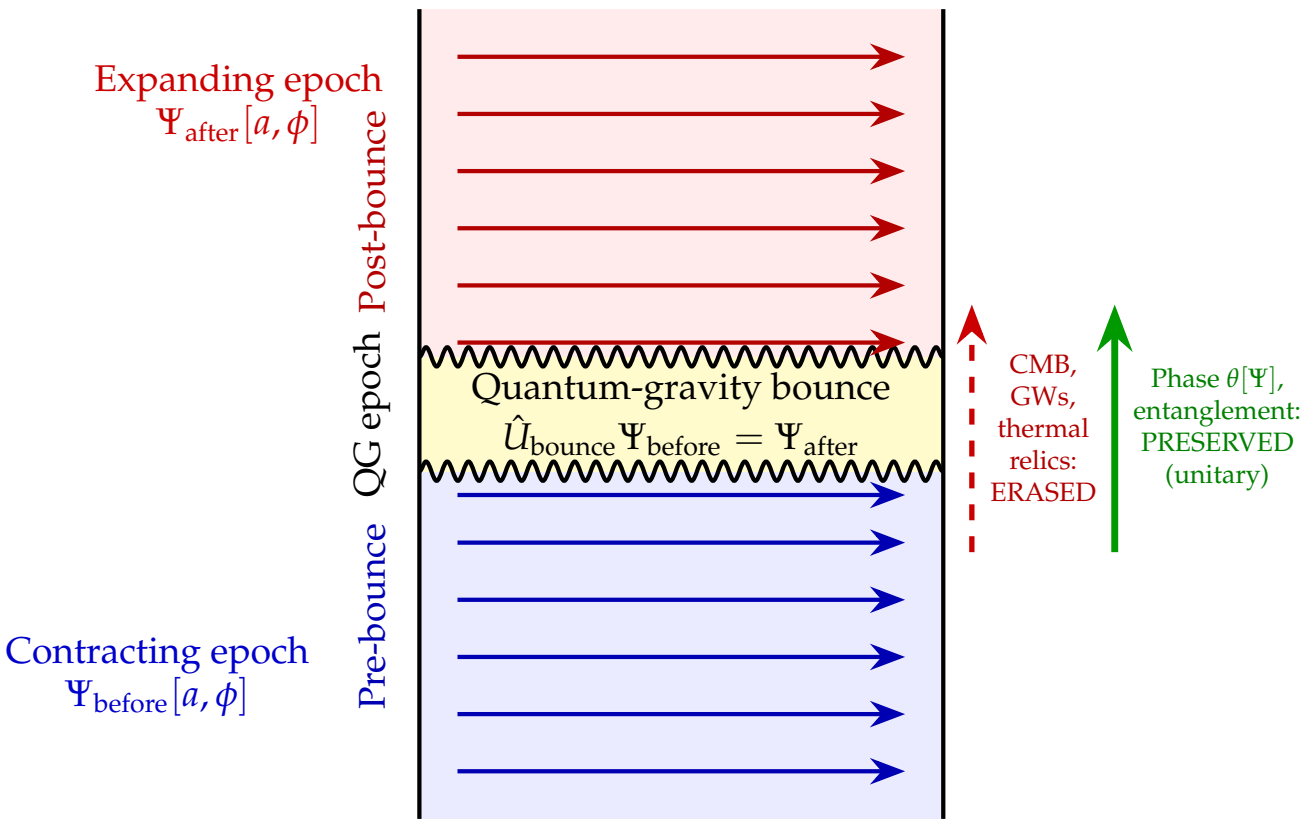
\section{Entropy Argument, Phase Memory, and the Unitary Bridge}
\label{sec:entropy}

Thermal entropy is bounded, and that bound requires a substrate.  The Bekenstein bound
\citep{Bekenstein1973} and the Bekenstein--Hawking entropy $S_{BH} = A/(4\lpl^2)$ are
properties of \emph{fields defined on a spacetime manifold}.  When the spacetime manifold
itself ceases to exist---as at a classical Big Crunch---every entropy functional defined on it
is categorically erased.

This erasure mechanism differs \emph{in kind}---not merely in degree---from information loss
into a black hole.  A gravitationally collapsing body creates a horizon \emph{within} a
pre-existing, spatially infinite spacetime; an external observer can, in principle, recover
information via Hawking radiation \citep{Hawking1975}.  At a cosmological bounce, no exterior
region exists: the compression is of the \emph{entire} spacetime simultaneously:
\begin{equation}
  \underbrace{g_{\mu\nu}^{\rm exterior} \neq 0}_{\text{black hole: substrate intact}}
  \qquad \text{vs.} \qquad
  \underbrace{g_{\mu\nu} \to 0 \;\text{everywhere}}_{\text{bounce: no substrate}.}
  \label{eq:bh_vs_bounce}
\end{equation}

\subsection*{Phase Entropy and Phase Fidelity}

The wave function $\Psi[h_{ij},\phi] = |\Psi|\,e^{i\theta[h_{ij},\phi]}$ is
a complex functional on superspace.  Its phase $\theta[h_{ij},\phi] = \arg(\Psi)$ encodes the
semiclassical flow---in the WKB limit, $\theta = \SCL/\hbar$---and carries all information
about which classical history the universe has followed.

We define the \textbf{phase entropy} as a functional on the distribution of phases over superspace:

\begin{align}
  S_\theta[\Psi] 
  &\equiv -\int \mathcal{D}[h]\,\mathcal{D}[\phi]\,
     |\Psi[h,\phi]|^2 \ln\frac{|\Psi[h,\phi]|^2}{\mathcal{Z}}
     \notag\\
  &\quad - \frac{1}{2\pi}\int_0^{2\pi} d\alpha 
     \int \mathcal{D}[h]\,
     \big|\nabla_h(\Psi e^{i\alpha})[h]\big|^2,
  \label{eq:S_theta_def}
\end{align}
where $\mathcal{Z}$ is the normalization of $|\Psi|^2$ over superspace.
The first term is the Shannon entropy of the modulus-squared distribution (amplitude entropy);
the second captures the coherence of the phase gradient across superspace, minimized when the
phase is deterministic (pure WKB) and maximized when the phase is uniformly distributed.

We define the \textbf{phase fidelity}:
\begin{equation}
  \mathcal{F}_{\rm bounce}
  \equiv
  \left|\int\!\mathcal{D}[h]\,\mathcal{D}[\phi]\;
    \Psi_{\rm after}^*[h,\phi]\cdot\hat{U}_{\rm bounce}\Psi_{\rm before}[h,\phi]
  \right|^2.
  \label{eq:F_bounce}
\end{equation}
For a unitary bounce $\mathcal{F}_{\rm bounce}=1$; for a classically chaotic bounce (BKL
Mixmaster oscillations \citep{BKL1970,Misner1969}) the bounce operator acquires a random
unitary component and $\mathcal{F}_{\rm bounce}<1$.

\begin{Proposition}[Phase entropy is bounce-invariant]
\label{prop:Stheta_invariant}
Let $\hat{U}$ be any unitary operator on the Hilbert space of the universal
wave function, i.e.\ $\hat{U}^\dagger\hat{U} = \mathds{1}$. Then
$S_\theta[\hat{U}\Psi] = S_\theta[\Psi]$.
\end{Proposition}

\begin{proof}
Unitarity implies $|\hat{U}\Psi[h]|^2 = |\Psi[\hat{U}^\dagger h]|^2$ up to
a Jacobian factor that equals unity for $\hat{U}$ induced by a field
redefinition on superspace.  Consequently, the amplitude entropy
$-\int|\Psi|^2\ln|\Psi|^2$ is invariant under $\hat{U}$, since the measure
$\mathcal{D}[h]$ transforms covariantly.  \\For the phase-coherence term:
$\big|\nabla_h(\hat{U}\Psi e^{i\alpha})[h]\big|^2 = \big|\nabla_h(\Psi e^{i\alpha})[\hat{U}^\dagger h]\big|^2$,
so integrating over $h$ with the invariant measure gives the same result as the original.
Both terms of~\eqref{eq:S_theta_def} are therefore invariant, and $S_\theta[\hat{U}\Psi] = S_\theta[\Psi]$.
\end{proof}

\begin{Corollary}
Under unitary quantum gravity, $S_\theta$ is a conserved quantity throughout
any cosmological evolution, including the Big Bounce. It is the natural
quantum-cosmological analogue of the classical (Liouville) invariant.
\end{Corollary}

\paragraph{Example: Phase entropy in mini-superspace.}
\label{par:S_theta_example}

To illustrate the definition~\eqref{eq:S_theta_def} and to 
demonstrate that $S_\theta$ is a computable quantity, we 
evaluate it explicitly in the simplest minisuperspace 
truncation: a single scale factor $a$ with wave function 
$\Psi(a) = R(a)e^{i\mathcal{S}(a)/\hbar}$, where $R(a) \geq 0$ 
is the modulus and $\mathcal{S}(a)$ is the phase. In this 
truncation, the functional derivative $\nabla_h$ reduces to 
the ordinary derivative $\partial_a$, and the phase entropy 
takes the form
\begin{align}
  S_\theta[\Psi] 
  &= -\int_0^\infty da\,|\Psi(a)|^2 
     \ln\frac{|\Psi(a)|^2}{\mathcal{Z}}
     \notag\\
  &\quad - \frac{1}{2\pi}\int_0^{2\pi} d\alpha 
     \int_0^\infty da\,
     \Big|\partial_a\big(\Psi(a) e^{i\alpha}\big)\Big|^2,
  \label{eq:S_theta_example}
\end{align}
with the normalization 
$\mathcal{Z} = \int_0^\infty da\,|\Psi(a)|^2$.

For the Hartle--Hawking wave function in the classically 
allowed region, the WKB form is
\begin{equation}
  \Psi_{\rm HH}(a) \approx R(a)\cos\!\left(
    \frac{S_{\rm cl}(a)}{\hbar} - \frac{\pi}{4}\right),
  \label{eq:Psi_HH_WKB_example}
\end{equation}
where $S_{\rm cl}(a) = \int_{a_0}^{a} da'\,\sqrt{-U_{\rm RS}(a')}$ 
is the classical action and $a_0$ is the turning point 
defined by $U_{\rm RS}(a_0) = 0$. Substituting 
\eqref{eq:Psi_HH_WKB_example} into 
\eqref{eq:S_theta_example}, the amplitude term becomes, up to 
normalization,
\begin{equation}
  -\int da\,|\Psi_{\rm HH}|^2 \ln|\Psi_{\rm HH}|^2 
  \;\sim\; \ln\!\left(\frac{\hbar}{\Delta S_{\rm cl}}\right)
  + \mathcal{O}(1),
  \label{eq:amplitude_entropy_example}
\end{equation}
where $\Delta S_{\rm cl}$ denotes the characteristic variation 
of $S_{\rm cl}$ over the WKB region. The phase-coherence 
term is minimized for the pure WKB wave function, since the 
phase gradient is stationary, and evaluates to a finite 
quantity of order unity. The total phase entropy is therefore
\begin{equation}
  S_\theta^{\rm HH} \;\sim\; 
  \ln\!\left(\frac{\hbar}{\Delta S_{\rm cl}}\right) 
  + \mathcal{O}(1).
  \label{eq:S_theta_HH_result}
\end{equation}

The key observation is that $S_\theta^{\rm HH}$ is a 
\emph{finite, well-defined quantity} that can be computed 
numerically for any specific inflationary potential $V(\phi)$ 
and brane tension $\lambda$. This distinguishes it sharply 
from the thermal entropy $S_{\rm th}$, which diverges at the 
bounce, and from the Weyl entropy $S_{\rm Weyl}$, which is 
undefined when the manifold ceases to exist. The same 
computation can be carried out for the Vilenkin wave function, 
yielding an analogous finite result whose numerical value 
differs from $S_\theta^{\rm HH}$; this difference provides a 
quantitative measure of the distinguishability between the 
two proposals at the level of phase information, complementary 
to the tunneling-exponent comparison discussed in Section~4.

\subsection*{Decoherence and the Apparent Loss of Coherence}

When the brane interacts with bulk Kaluza--Klein modes, the reduced density matrix of the brane,
obtained by tracing over bulk degrees of freedom
$\rho_{\rm brane}[h,h'] = \int\mathcal{D}[\phi_{\rm bulk}]\,\Psi[h,\phi_{\rm bulk}]\Psi^*[h',\phi_{\rm bulk}]$,
loses off-diagonal coherence and its von~Neumann entropy
$S_{\rm vN} = -\mathrm{Tr}(\rho_{\rm brane}\ln\rho_{\rm brane})$ increases.
However, the \emph{total} wave function $\Psi[h,\phi_{\rm bulk}]$ remains pure, and
$S_\theta[\Psi_{\rm total}]$ remains constant.  The apparent loss of coherence in the reduced
state is an artefact of the partial trace: information is redistributed into brane--bulk
entanglement that is inaccessible to a brane-local observer.

Table~\ref{tab:entropy_comparison} contrasts all relevant entropy measures across the bounce.

\begin{table}[htbp]
\centering
\small
\caption{Comparative behaviour of entropy measures across the quantum bounce.
``Substrate'' denotes the geometric structure required for the entropy to be defined.
``Survives bounce?'' indicates whether the quantity retains physical meaning across the
quantum-gravity epoch.}
\label{tab:entropy_comparison}
\renewcommand{\arraystretch}{1.45}
\setlength{\tabcolsep}{4pt}
\begin{tabularx}{\textwidth}{>{\raggedright\arraybackslash}p{2.7cm}
                              >{\centering\arraybackslash}p{2.2cm}
                              >{\centering\arraybackslash}p{2.0cm}
                              >{\centering\arraybackslash}p{2.0cm}
                              >{\centering\arraybackslash}X}
\toprule
\textbf{Entropy / quantity}
  & \textbf{Required substrate}
  & \textbf{At bounce}
  & \textbf{Survives?}
  & \textbf{Carries memory?} \\
\midrule
Thermal $S_{\rm th}$
  & Lorentzian manifold + fields
  & $\to\infty$ (classical divergence)
  & \textbf{No}
  & No \\[2pt]
Weyl curvature $S_{\rm Weyl}$
  & Riemannian geometry
  & Diverges
  & \textbf{No}
  & No \\[2pt]
Bekenstein--Hawking $S_{BH}$
  & Horizon 2-surface
  & Undefined (no horizon)
  & \textbf{No}
  & No \\[2pt]
von~Neumann $S_{\rm vN}$ (reduced)
  & Hilbert-space bipartition
  & Finite (quantum)
  & \textbf{Partially}
  & Partially (if bipartition survives) \\[2pt]
Amplitude entropy $-\int|\Psi|^2\ln|\Psi|^2$
  & Superspace
  & Finite, conserved
  & \textbf{Yes} (unitary)
  & Yes (partial) \\[2pt]
Phase entropy $S_\theta$ (this work)
  & Superspace
  & Finite, conserved
  & \textbf{Yes} (unitary)
  & \textbf{Yes --- complete} \\[2pt]
Phase fidelity $\mathcal{F}_{\rm bounce}$ (this work)
  & Superspace
  & $=1$ (unitary bounce)
  & \textbf{Yes} (unitary)
  & \textbf{Yes --- complete} \\
\bottomrule
\end{tabularx}
\end{table}
\section{Observational Consequences}
\label{sec:obs}

Phase memory is, by definition, not directly observable---$\Psi$ is not a
classical field whose value can be measured at a detector.  Its imprints must
manifest as statistical properties of quantum perturbations that deviate from
what a universe without pre-bounce history would predict.

The phase of the post-bounce wave function, via the WKB relation, encodes
specific correlations between long-wavelength modes set before the bounce and
modes generated during inflation.  In standard slow-roll inflation, the primordial
bispectrum $B(k_1,k_2,k_3) = \langle\delta\phi_{k_1}\delta\phi_{k_2}\delta\phi_{k_3}\rangle$
is suppressed below cosmic-variance sensitivity for single-field models in the
Bunch--Davies vacuum \citep{BunchDavies1978}.  If pre-bounce phase imprints a
coherent pattern of inter-mode entanglement, the bispectrum acquires an
oscillatory correction:
\begin{equation}
  \Delta B(k_1,k_2,k_3)
  \sim \mathcal{F}_{\rm bounce}\cdot B_0(k_1,k_2,k_3)
       \cdot\sin\!\left(\sum_i k_i\,\eta_{\rm bounce}\right),
  \label{eq:non_G}
\end{equation}
where $\eta_{\rm bounce}$ is the conformal time at the bounce.  The amplitude is suppressed
by $\mathcal{F}_{\rm bounce}$, but its \emph{phase} is a direct imprint of $S_\theta$
carried across the bounce.

The RS correction to the scalar primordial spectrum is \citep{Maartens2010,Langlois2003}:
\begin{equation}
  \mathcal{P}_S^{RS}(k)
  = \mathcal{P}_S^{GR}(k)
    \left(1 + \frac{\rho_*}{2\lambda}\right)^{-1}
    \left(1 + \frac{2\rho_*}{\lambda}\right),
  \label{eq:PS_RS}
\end{equation}
where $\rho_*$ is the energy density at Hubble exit for mode $k$.
For high-scale RS ($\lambda \sim \Mfive^{4}$) the correction is sub-percent on CMB scales;
for low-scale RS ($\lambda \sim (10~\text{TeV})^4$) it can reach order unity on large angular
scales.

A non-Bunch--Davies initial state modifies the scalar power spectrum with oscillatory features
\citep{Easther2001,Danielsson2002}:
\begin{equation}
  \mathcal{P}_S(k)
  = \mathcal{P}_S^{BD}(k)
    \left[1 + \epsilon_\beta\cos\!\left(2\,\frac{k}{k_*} + \phi_0\right)\right],
  \label{eq:non_BD}
\end{equation}
where $\epsilon_\beta \propto \mathcal{F}_{\rm bounce}$, $k_* \sim \eta_{\rm bounce}^{-1}$,
and $\phi_0$ is the phase inherited from $\theta[\Psi_{\rm before}]$.
Detection of such oscillatory features with a specific phase relationship across CMB
multipoles---and consistency between the phase measured in the temperature and $E$-mode
polarization spectra---would constitute indirect but physically motivated evidence for quantum
phase memory across the bounce.  Future experiments (CMB-S4, LiteBIRD) are sensitive to
$|\epsilon_\beta| \gtrsim 10^{-2}$ at $2\sigma$ confidence, and space-borne gravitational-wave
detectors (LISA, DECIGO, BBO) could constrain the tensor-to-scalar ratio in the RS ekpyrotic
scenario \citep{Boyle2004}.

\section{Discussion and Conclusions}
\label{sec:conclusions}

This paper establishes, to our knowledge for the first time, a systematic
three-level correspondence between the Hartle--Hawking no-boundary proposal and
the Vilenkin tunneling proposal on the one side, and the dynamical structure of
Randall--Sundrum brane cosmology on the other.

The derivation of the RS-modified WdW equation presented here improves upon the structure of
earlier analyses by grounding the quantization in the full five-dimensional ADM Hamiltonian,
following the programme of \citep{KoyamaSoda2000}.  Starting from the five-dimensional bulk
action~\eqref{eq:S_RS}, we derived the canonical momenta~\eqref{eq:pi_R}--\eqref{eq:p_brane},
imposed junction conditions~\eqref{eq:junction}, fixed the gauge~\eqref{eq:gauge},
and solved the bulk constraints~\eqref{eq:bulk_solution} to obtain the effective brane
action~\eqref{eq:S_eff} with Hamiltonian constraint~\eqref{eq:H_eff}.  Canonical quantization
of this effective action yields the WdW equation~\eqref{eq:WdW_full} with potential~\eqref{eq:U_RS_final}.
The quadratic density correction $\rho^2/(2\lambda)$ arises dynamically from the junction
conditions and is not inserted by hand, which justifies its use in the quantum context within
the semiclassical regime established in Section~\ref{sec:assumptions}.
The identity of (Proposition~\ref{prop:WKB_instanton}) provides 
a cross-check of the WdW derivation: the tunneling exponent 
obtained by canonical quantization of the effective brane action 
coincides exactly with the on-shell Euclidean action of the 
compact five-dimensional instanton, which is the saddle point 
of the Hartle--Hawking path integral.
At the Euclidean path-integral level, the no-boundary saddle maps to a compact Euclidean
AdS$_5$ geometry with a closed brane \citep{HawkingHertogReall2000}; Vilenkin's outgoing-mode
condition maps to brane nucleation from the bulk, formally identical to vacuum bubble nucleation
in five dimensions.  At the WKB level, the RS correction to the tunneling exponent is
calculable from~\eqref{eq:delta_exponent} and is positive for $\mathcal{C}=0$, predicting an
enhanced tunneling probability relative to four-dimensional GR.  At the holographic level,
the AdS/CFT correspondence recasts the cosmological wave function as a CFT partition function
with a UV cutoff, providing a non-perturbative definition of both boundary conditions in terms
of CFT data.

The entropy argument for classical memory erasure at the bounce is more decisive than is
commonly appreciated.  The distinction between compression \emph{within} spacetime and
compression \emph{of} spacetime is categorical: in the former case an intact exterior spacetime
provides a substrate for information retrieval via Hawking radiation \citep{Hawking1975}; in
the latter case no such substrate exists.  The phase entropy $S_\theta$ defined here is
invariant under any unitary bounce operator (Proposition~\ref{prop:Stheta_invariant}) and
constitutes a genuine conserved quantity of quantum cosmology---the natural quantum analogue
of the classical Liouville invariant---that threads unbroken through an unlimited number of
bounce cycles.

Three limitations of the present framework deserve explicit acknowledgement.
The minisuperspace approximation truncates the infinite-dimensional superspace to two degrees
of freedom, discarding all inhomogeneous perturbation modes; including these would generate
an infinite tower of harmonic-oscillator corrections to the WdW equation and could modify
both $S_\theta$ and $\mathcal{F}_{\rm bounce}$.
The unitarity of $\hat{U}_{\rm bounce}$ is assumed---it holds in loop quantum cosmology
\citep{Bojowald2001,Ashtekar2011} but is not a derived result in full quantum gravity so the classical singularity is replaced 
by a quantum bounce at the critical density $\rho_c \sim 0.41\rho_{\rm Pl}$ 
\citep{Ashtekar2006}, and the WdW equation is replaced by a 
difference equation in the volume eigenvalue.
The AdS/CFT dictionary, while precise in the string-theoretic RS2 context \citep{Maldacena1998},
has not been rigorously established for the cosmological brane at finite $y$-position.
These are avenues for future development, not flaws in the structural correspondences
established here.

The deepest open question is the value of $\mathcal{F}_{\rm bounce}$ in realistic quantum
gravity.  If quantum gravity is fully unitary across the bounce, $\mathcal{F}_{\rm bounce}=1$
and successive cycles carry perfect quantum memory.  The observational handle on this
question lies in the amplitude $\epsilon_\beta$ of oscillatory features in the primordial
power spectrum~\eqref{eq:non_BD} and in the phase consistency between scalar and tensor
perturbations---both within reach of forthcoming CMB-S4 and space-borne gravitational-wave
observatories.

\section*{Data availability}No new data were created or analyzed in this study. Data sharing is not applicable to this article.

\section*{Acknowledgments}
We thank the referees for their constructive feedback which
signifi cantly improved this work. \\
The author acknowledges the authors of Refs.~\Citep{HawkingHertogReall2000} and
\citep{KoyamaSoda2000}, whose foundational Hamiltonian and path-integral treatments of
braneworld quantum cosmology directly informed the derivation presented in
Section~\ref{sec:RS}.

\section*{Funding}

This research did not receive any specific grant from funding agencies in the public,
commercial, or non-profit sectors.

\section*{Competing Interests}

The author declares no competing interests, financial or non-financial, that could be
reasonably \\perceived as influencing the research presented in this manuscript.

\section*{Ethics Statement}

This research involves purely theoretical and mathematical investigations in high-energy
physics. \\ No human participants, animal subjects, or personally identifiable data were
involved.

\section*{License}

\noindent\textit{CC-By Attribution 4.0 International}

\bibliographystyle{plainnat}

\end{document}